\documentclass[aps, prb, reprint]{revtex4-2}
\usepackage{graphicx}

\usepackage{amsfonts}
\usepackage{amsmath}
\usepackage{amssymb}
\usepackage{braket}
\usepackage{xcolor}
\usepackage{tabularx}
\usepackage{graphicx} 
\usepackage{hyperref}
\usepackage[normalem]{ulem} 
\usepackage{overpic}
\usepackage[caption=false]{subfig}
\newcommand{\B}{\mathbf}

\hypersetup{
    colorlinks,
    citecolor=blue,
    filecolor=blue,
    linkcolor=blue,
    urlcolor=blue}

\begin{document}

\title{
Microscopic Theory of Ultrafast Charge-Density-Wave Dynamics}

\author{Vishal K. Sharma\href{https://orcid.org/0009-0004-1562-0525}{\includegraphics[scale=0.03]{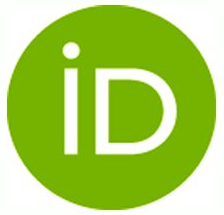}}, Yash Palan, Falko Pientka}
\affiliation{Institute for Theoretical Physics, Goethe University, Frankfurt am Main, Germany}

\date{\today}

\begin{abstract}    
    We present a microscopic theory of photoexcited charge-density-wave (CDW) dynamics in the two-dimensional Holstein model using a time-dependent non-Gaussian variational ansatz. We map out the real-time response across different optical driving regimes. For subgap pumping, energy absorption crosses over from perturbative multiphoton melting to a field-driven tunneling regime as the CDW gap collapses. Conversely, for above-gap pulses, a non-adiabatic electronic drive selectively pumps coherent phonons at the nesting vector, transiently amplifying the lattice distortion beyond its equilibrium value. Our results highlight important consequences of the microscopic dynamics for the ultrafast melting or light-induced enhancement of broken-symmetry phases, which cannot be captured in phenomenological or mean-field theories.

    \end{abstract}

\maketitle

\section{Introduction}

Ultrafast optical excitation has emerged as a versatile tool for probing and manipulating broken-symmetry phases in correlated solids~\cite{delaTorre2021}. In many of these systems, electronic order is directly coupled to a distortion of the underlying crystal lattice. Optical driving can have competing effects on such interacting electron-lattice systems: while energy absorption tends to suppress order through heating, nonthermal pathways can instead stabilize~\cite{switching_hidden_state,Mitrano2016,zhou2021nonequilibrium} or even transiently enhance ordered states~\cite{Kogar_2020,rettig_arpes_DyTE3_persistent_cdw,Nova2019,Singer_at_al}. Distinguishing these regimes requires a microscopic understanding of how energy is absorbed by the electrons and transferred to the lattice on ultrafast timescales.

Charge-density-wave (CDW) insulators, in which a periodic modulation of the electronic density is coupled to a static lattice distortion~\cite{gruner1988dynamics,gruner2018density}, offer a platform for studying such coupled electronic and structural dynamics out of equilibrium. Because the electronic subsystem responds much faster than the lattice, optical pulses can suppress the electronic order on femtosecond timescales and trigger coherent oscillations of the collective amplitude mode~\cite{Shen_arpes_CDW_melting_and_AM_TbTE3,eichberger2010snapshots,cdw_melting_demser,Cavalleri_cdw_melting}. Describing how these coherent lattice dynamics compete with incoherent electronic excitations across different driving regimes remains a theoretical challenge: standard mean-field and Ginzburg-Landau-type approximations treat the lattice classically and neglect electron-phonon entanglement, while exact numerical methods are largely restricted to one dimension.

In this work, we investigate the dynamics of a two-dimensional Peierls-type CDW insulator within the single-band Holstein model using a time-dependent non-Gaussian variational ansatz~\cite{Shi2018,shi_jiang_2026}. By combining a generalized polaron transformation with a Gaussian state for the electrons and phonons, this approach retains explicit electron-phonon entanglement. We use this formalism to analyze the real-time response of the CDW state following optical excitation.

We find that depending on the parameters of the optical pulse, photoexcitation can either melt the CDW order or transiently amplify the coherent lattice distortion beyond its equilibrium value. These different responses can be identified with displacive or impulsive lattice dynamics, respectively, and can be understood in terms of a phenomenological time-dependent Ginzburg-Landau (TDGL) theory~\cite{Schaefer,maklar2021nonequilibrium}. In addition, our simulations reveal distinctive features that go beyond an order-parameter picture and require a microscopic treatment. In particular, the role of incoherent electronic excitations at strong driving as well as polaron drag forces are important for a full understanding of the quantum dynamics of the coupled system.

The remainder of this paper is organized as follows. In Sec.~\ref{sec:model}, we introduce the two-dimensional Holstein model, the non-Gaussian variational ansatz, and the resulting equations of motion under optical driving. In Sec.~\ref{sec:dynamics}, we present the results of the time evolution of the electronic and lattice order parameters in different regimes and identify conditions for melting and transient enhancement of CDW order. Finally, we discuss the broader implications and future extensions of our results in Sec.~\ref{sec:discussion}.

\section{Non-Gaussian Variational States}\label{sec:model}

As a minimal model for a Peierls-type CDW instability, we consider the single-band Holstein model
\begin{align}\label{holstein_hamiltonian}
    H =& -\sum_{ij,\sigma} t_{ij} c^{\dagger}_{i\sigma} c_{j\sigma} + \omega_{0}\sum_{i}b^{\dagger}_i b_i \nonumber \\
    & + g \sum_{i, \sigma} (b^{\dagger}_{i} + b_i ) n_{i\sigma} - \mu \sum_{i,\sigma} n_{i\sigma},
\end{align}
where $c_{i\sigma}$ ($c^\dagger_{i\sigma}$) annihilates (creates) an electron with spin $\sigma$ at site $i$, $n_{i \sigma} = c^\dagger_{i\sigma} c_{i\sigma}$ is the local density operator, and $b_i$ ($b_i^\dagger$) denotes the phonon annihilation (creation) operator for a dispersionless local mode with frequency $\omega_0$. The parameters $t_{ij}$, $\omega_0$, and $g$ quantify the electron hopping, the bare phonon frequency, and the local electron-phonon coupling strength, respectively. We restrict our analysis to nearest-neighbor hopping $t_{ij} = t$ on a $10\times 10$ square lattice with periodic boundary conditions. The properties of the system are conveniently parameterized by the effective coupling constant $\gamma= g^{2}/4\omega_0 t$. Throughout this paper, we fix the chemical potential at $\mu = - 2g^{2}/\omega_0$, which stabilizes a half-filled CDW ground state.

\begin{figure}[t]
    \begin{overpic}[width=0.9\linewidth]{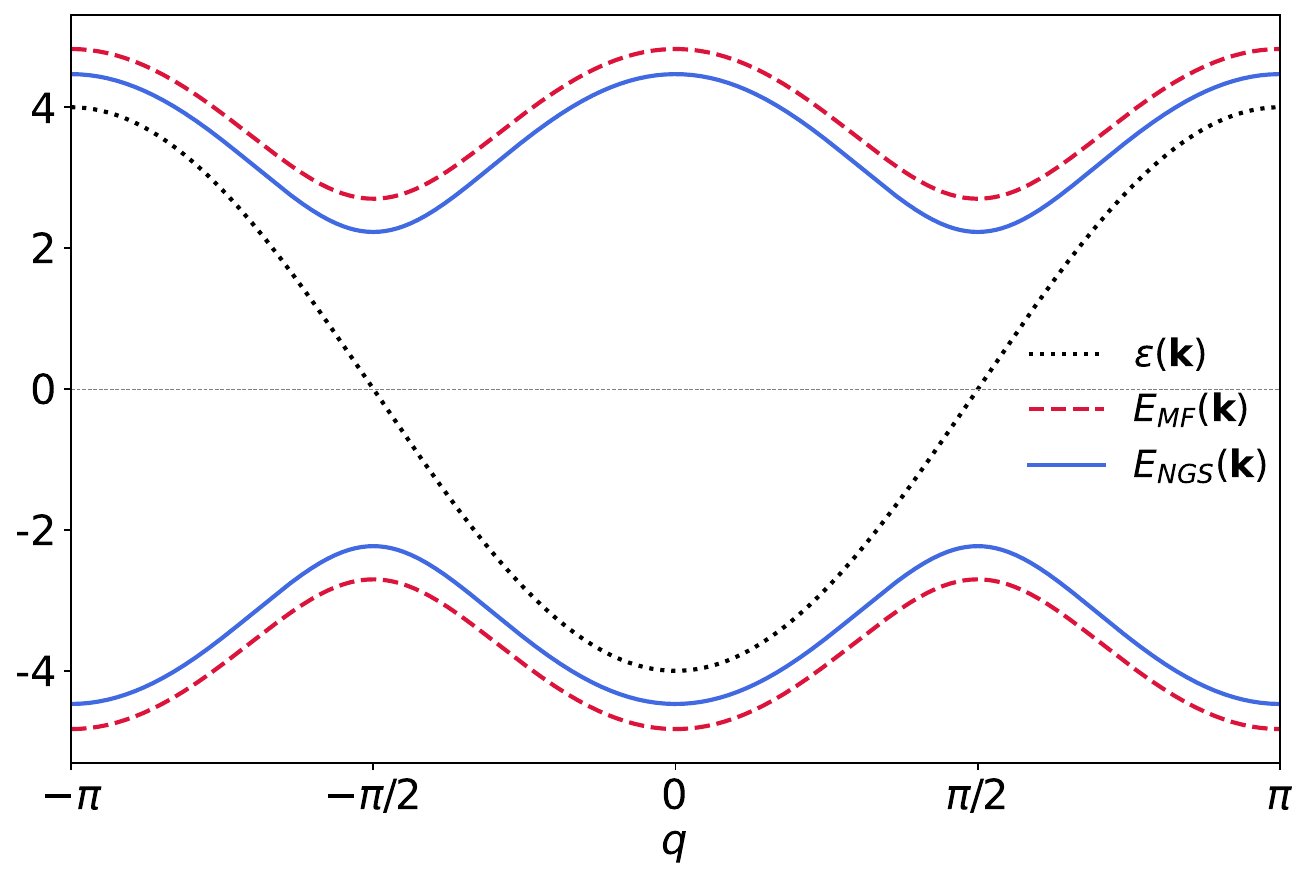}
        \put(-4,68){(a)}
    \end{overpic}
    \hfill
    \begin{overpic}[width=0.7\linewidth]{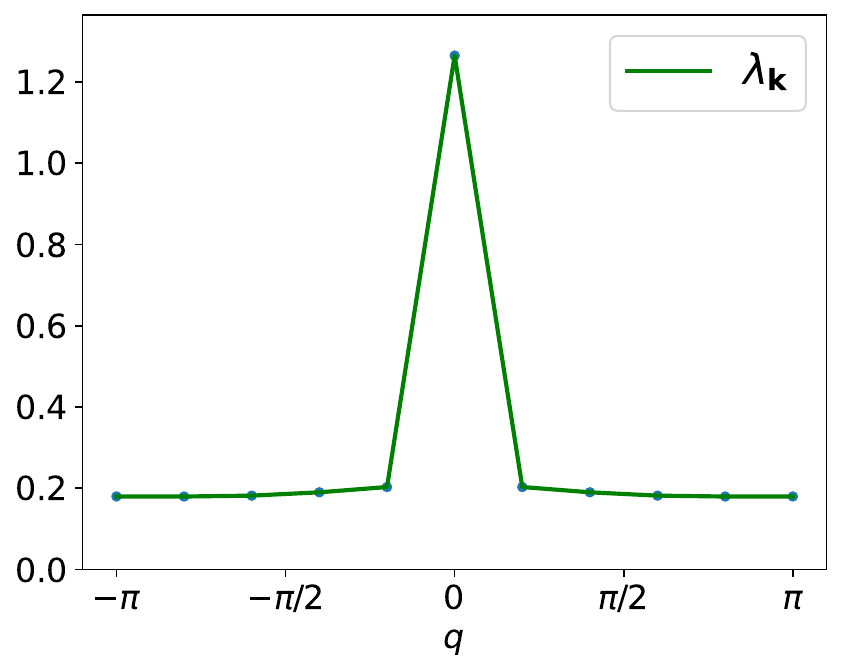}
        \put(-10,74){(b)}
    \end{overpic}
    \caption{(a) Electronic spectrum $E_{\rm NGS}$ of the CDW ground state (for an infinite system) obtained from the non-Gaussian variational approach plotted together with the mean-field spectrum $E_{\rm MF}$ and the bare electronic dispersion $\varepsilon(\B k)$  along the diagonal in momentum space $\B k=(q,q)$. (b)
    Variational parameter $\lambda_{\B k=(q,q)}$ along the same diagonal in momentum space for the $10\times10$ lattice.
    System parameters are $t =1, \omega_0=1, \gamma = 0.4$.
    }
\label{fig:cdw_groundstate}
\end{figure}

We describe the system using a non-Gaussian variational ansatz \cite{Shi2018} of the form
\begin{align}\label{Non-Gaussian_state}
    \ket{\Psi \{\lambda, \Delta_R, \Gamma_R, \Gamma_m\} } = U_S\ket{\psi_{\rm GS} \{\Delta_R, \Gamma_R,\Gamma_m \} },
\end{align}
where $\ket{\psi_{\rm GS}}$ describes a Gaussian product state of electrons and phonons characterized by the electronic (phononic) covariance matrix $\Gamma_{m/R}$ and the displacement vector $\Delta_R$, and the generalized polaron transformation
\begin{align}\label{NG-transformation}
    U_S = \exp\Bigl[-\sum_{ij, \sigma} \lambda_{ij} ( b^{\dagger}_{i} - b_i) c^{\dagger}_{j \sigma} c_{j \sigma}\Bigr]
\end{align}
introduces explicit electron-phonon entanglement via the variational parameters $\lambda_{i, j}$. 

To obtain the CDW ground state, we first perform the imaginary time evolution of the variational parameters $\{\lambda, \Delta_R, \Gamma_R, \Gamma_m\}$ at half filling, following Ref.~\onlinecite{Shi2018} (for details see App.~\ref{appendixA}). We then evaluate the real-time evolution of this state, writing the Schr\"odinger equation $d_t \ket{\Psi} = -i H \ket{\Psi}$ as
\begin{align}
d_t \ket{\psi_{\rm GS} } = -i \tilde{H} \ket{\psi_{\rm GS}},\label{EOM}
\end{align}
where the transformed Hamiltonian $\tilde{H} = U_S^\dagger H U_S$ reads $\tilde{H}  =H_{\rm ph}+H_{\rm el}$. It comprises the lattice term
\begin{align}\label{Hph}
   H_{\rm ph}&= \omega_0 \sum_{i} b^{\dagger}_{i} b_{i} + \sum_{ij,\sigma} \tilde{g}_{i, j} (b^{\dagger}_{i} + b_{i} ) c^{\dagger}_{j\sigma} c_{j\sigma}
\end{align}
which includes the renormalized coupling $ \tilde{g}_{i, j}  = g \delta_{i, j} - \omega_0 \lambda_{i, j }$ to the electrons, as well as the electronic term
\begin{align}\label{Hel}
   H_{\rm el} &=- \sum_{ij,\sigma} (\tilde{t}_{ij}+\tilde{\mu}_i\delta_{ij}) c^{\dagger}_{i \sigma} c_{j\sigma}  + \sum_{ij, \sigma\sigma' } V^e_{ij} c^\dagger_{i \sigma} c^{\dagger}_{j\sigma'} c_{j\sigma'} c_{i\sigma},
\end{align}
where we have defined $\tilde{\mu}_i = \mu - V^e_{ii}$, the hopping amplitude
\begin{align}\label{hopping_amplitude}
     \tilde{t}_{ij} & = t_{ij} \exp \Bigl[ -\sum_{l}(b_l^\dagger - b_l)(\lambda_{li} - \lambda_{lj}) \Bigr],
\end{align}
includes the polaronic dressing, and the phonon-mediated electron-electron interactions are given by $   V^{e}_{i j}  = \omega_0 \sum_{l} \lambda_{li} \lambda_{lj}   - g \lambda_{i j} - g \lambda_{j i}$.

To simplify the formalism, we have assumed the non-Gaussian parameters $\lambda_{ij}$ in Eq.~(\ref{EOM}) to be constant in time. We expect this to be an accurate approximation as these parameters mainly depend on the constant coupling strength $g$. The dynamical coupling of the electrons to the lattice is already taken into account by the time-dependent phonon-operators in the electron-phonon coupling and dynamical non-Gaussian parameters would describe higher order effects.

\begin{figure*}[t]
\hspace{.8em}
    \begin{overpic}[width=0.3\linewidth]{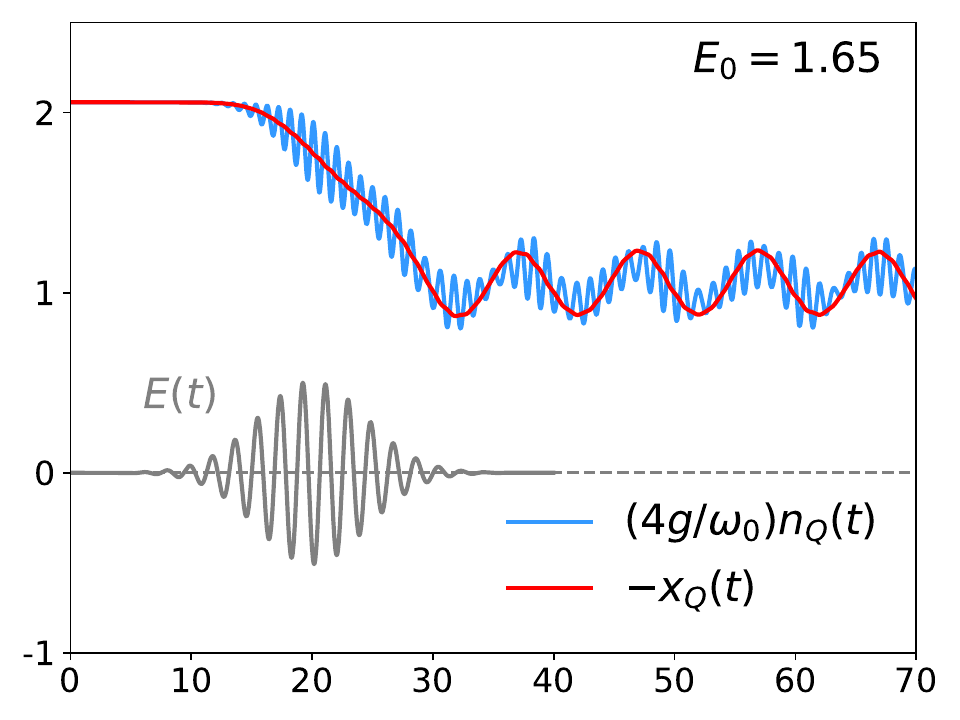}
        \put(-4,68){(a)}
    \end{overpic}
    \hfill
    \begin{overpic}[width=0.3\linewidth]{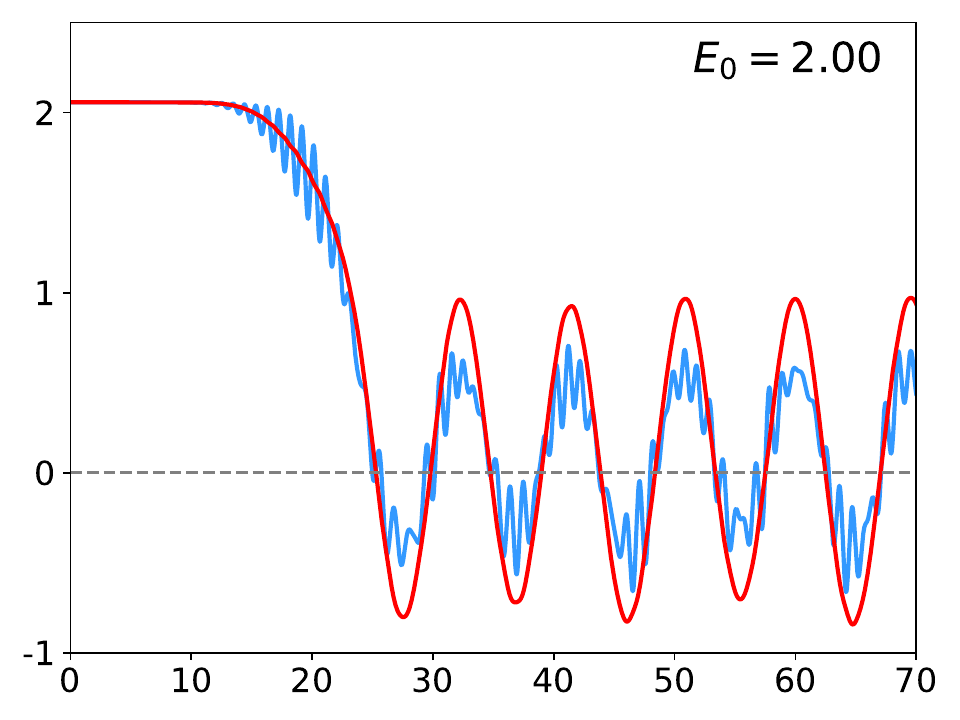}
        \put(-4,68){(b)}
    \end{overpic}
    \hfill
    \begin{overpic}[width=0.3\linewidth]{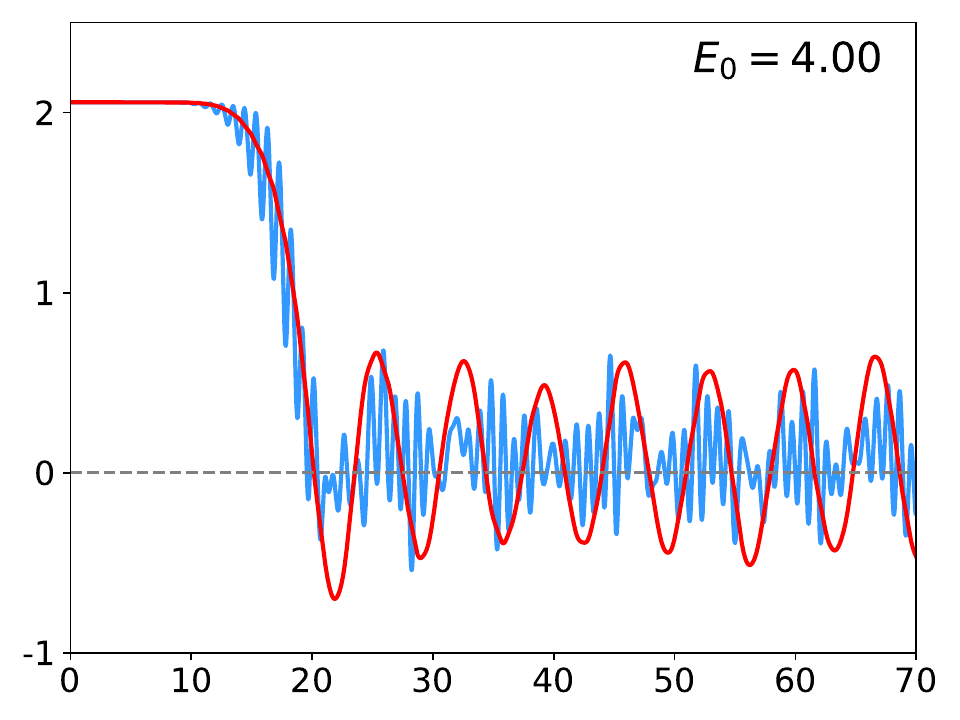}
        \put(-4,68){(c)}
    \end{overpic}\\
    \begin{overpic}[width=0.32\linewidth]{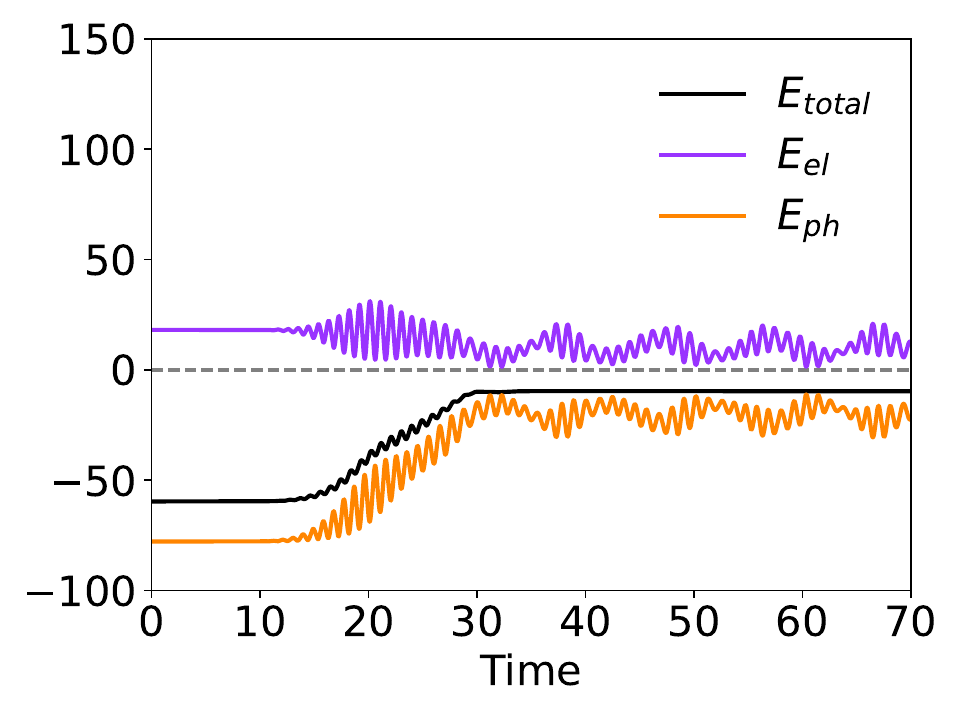}
        \put(-4,68){(d)}
    \end{overpic}
    \hfill
    \begin{overpic}[width=0.32\linewidth]{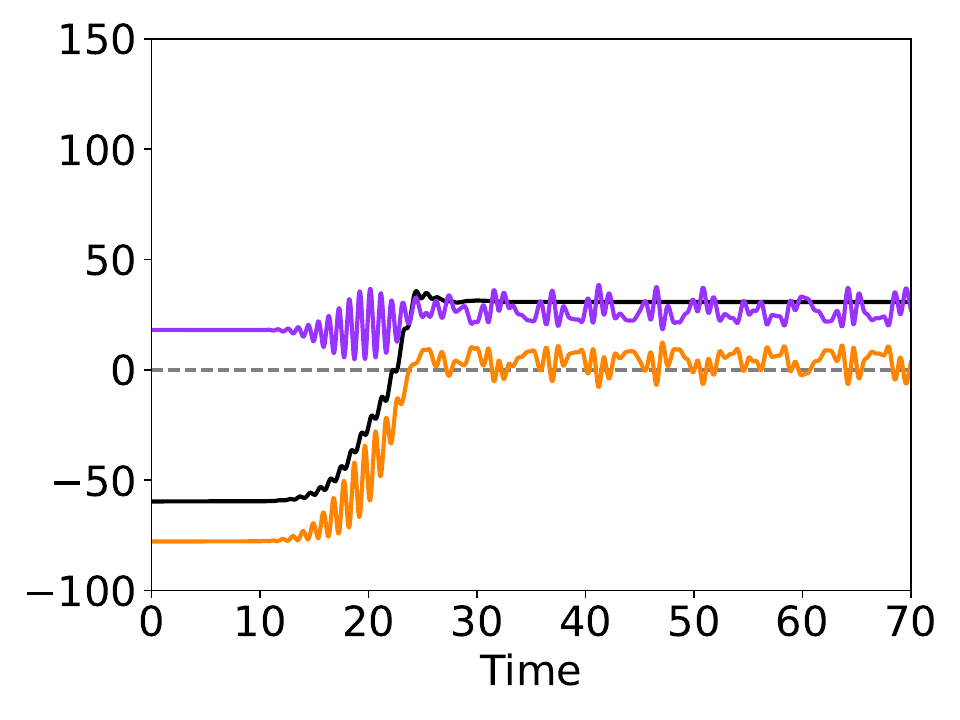}
        \put(-4,68){(e)}
    \end{overpic}
    \hfill
    \begin{overpic}[width=0.32\linewidth]{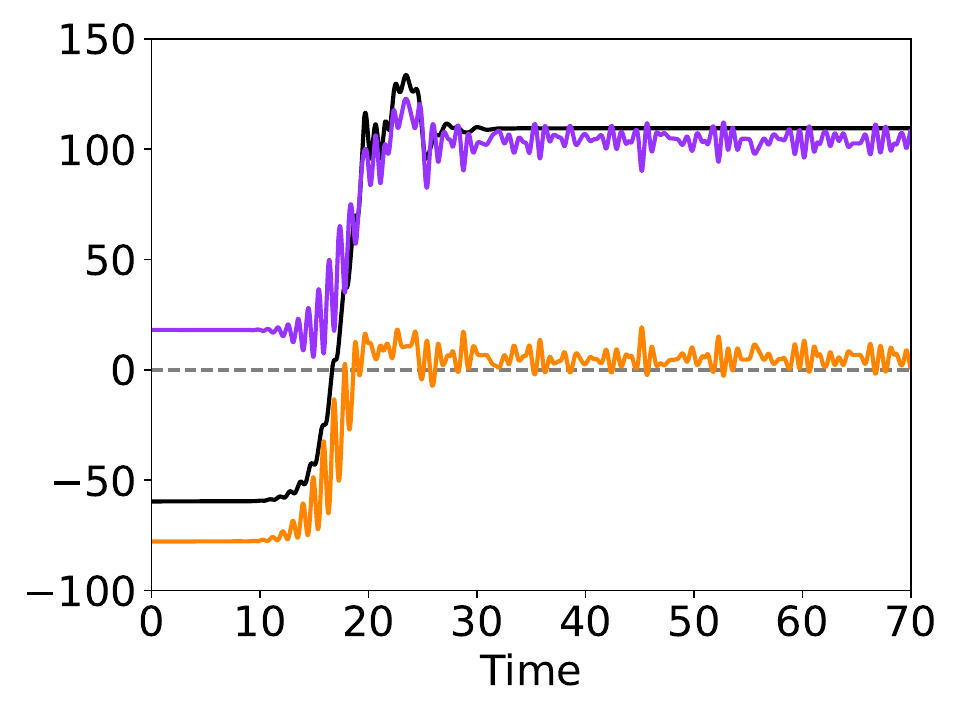}
        \put(-4,68){(f)}
    \end{overpic}
    \caption{     (a-c) Time evolution of the atomic displacement $x_Q$ (red line) and the electronic density $n_Q$ (blue line) at the CDW wavevector after excitation with a pulse (profile denoted by gray line), whose amplitude $E_0$ is increased from left to right.
     (d-f) Time evolution of the corresponding expectation values of the total energy $E_{\rm tot}=\braket{\tilde{H}}$, the electronic energy
     $E_{\rm el}=\braket{H_{\rm el}}$, and the lattice energy $E_{\rm ph}=\braket{H_{\rm ph}}$ (which includes the electron-phonon coupling) given by Eqs.~(\ref{Hph}) and (\ref{Hel}). The parameters of the systems are here and in all the following plots: $t=1, \omega_0 = 1, \gamma =0.4$, and  $\mu = -8\gamma$,  for which the system has a CDW ground state with a gap $\Delta = 4.46$. The pulse has a frequency $\omega_p = 0.75\Delta$ and a width $\sigma_p = 20/\Delta=4.48$.}
    \label{fig:melting_supgap}
\end{figure*}

We evaluate Eq.~(\ref{EOM}) in terms of the Gaussian parameters (see Ref.~\cite{Shi2018} and App.~\ref{appendixA}). From this we obtain the observables, e.g, the non-Gaussian expectation values $\braket{\ldots}$ of the atomic displacement $x_i = \langle b_i+b_i^\dagger\rangle$ and momentum $p_j = i\langle b_j^\dagger - b_j\rangle$.  The corresponding Ehrenfest equations read
\begin{align}\label{phonon_equation_ehrenfest}
& \partial_t x_{i} = \omega_0 p_i;\\
& \partial_t p_i
= -\omega_0 x_i - 2g \sum_{\sigma}  \langle c^\dagger_{i\sigma}c_{i\sigma}\rangle. \label{phonon_equation_ehrenfest2}
\end{align}
Because we take the expectation values with respect to the non-Gaussian state, these expressions are valid in the lab frame, where the phonons are coupled to the electrons by the bare electron-phonon coupling $g$. To characterize the CDW ground state at half filling, we will specifically focus below on the Fourier component at $\B Q=(\pi,\pi)$, introducing the short-hand  notation for the staggered density per spin, $n_Q = (1/2N) \sum_{\B k,\sigma} \langle c^{\dagger}_{\B k+\B Q,\sigma} c_{\B k,\sigma} \rangle$, and the atomic displacement $x_Q=(1/N)\sum_i \exp(-i\B Q\cdot \B r_i)x_i$.

Figure~\ref{fig:cdw_groundstate}(a) shows the resulting ground-state quasiparticle spectrum (for an infinite system) together with the static mean-field dispersion along the diagonal in momentum space $\B k=(q,q)$, while Fig.~\ref{fig:cdw_groundstate}(b) displays the corresponding momentum-space variational parameters $\lambda_{\B q}$ for the $10\times10$ lattice. Because the CDW state is translationally invariant up to the $\B Q = (\pi,\pi)$ staggering, $\lambda_{ij}$ is diagonal in momentum space with $\lambda_{\B q=0} = g/\omega_0$ and a nearly uniform finite value for $\B q\neq 0$.
At the nesting vector $\B Q = (\pi,\pi)$, the effective CDW gap $\Delta_{\mathrm{CDW}} = |\tilde{g}_{\B Q} x_{\B Q} - 2\omega_0\lambda_{\B Q}^2 n_{\B Q}|$ combines the renormalized lattice distortion ($\tilde{g}_{\B Q} x_{\B Q}$) with the residual polaron-mediated interaction ($-2\omega_0\lambda_{\B Q}^2 n_{\B Q}$)~\cite{PhysRevResearch.2.043258}, yielding a smaller single-particle gap $\Delta = 2\Delta_{\mathrm{CDW}}$ [Fig.~\ref{fig:cdw_groundstate}(a)] than mean-field theory.

The excitation by a laser pulse is incorporated as 
    $t_{ij} \rightarrow t_{ij} \exp[-i \B A\cdot(\B r_i - \B r_j)],$
where the vector potential $\B A(t) = - \int_{0}^{t} dt'\B E(t')$ is given in terms of the electric field of the pulse, $\B E = \B E_{0} \sin(\omega_p t) \exp[-(t - t_{0})^{2}/2 \sigma_p^{2}]$ with time $t_0=20$, pump frequency $\omega_p$, and pulse width $\sigma_p$. In the following we choose a polarization along the diagonal $\B E_0\parallel(1, 1)$, although our results do not change qualitatively for a different choice.

\section{Time evolution of the CDW state}\label{sec:dynamics}

\subsection{Melting of CDW order}
The dynamics of the electronic ($n_Q$) and phononic ($x_Q$) order parameters after the impact of a laser pulse with a subgap frequency are shown in Fig.~\ref{fig:melting_supgap}(a-c) with increasing pulse fluence from left to right. For weak excitation [panel (a)], we observe a partial melting of the CDW order signaled by a suppression of the time-averaged amplitude of both order parameters after the pulse has passed. In addition, both order parameters show weak coherent in-phase oscillations around this average with an angular frequency $\sim 0.63$ which matches the expected frequency of the amplitude mode in the intermediate coupling regime $\Omega_{\rm AM}=\gamma^{1/2}\omega_0$ \cite{Lee1974}.
In addition, the electronic order parameter also shows fast oscillations, which can be associated with density fluctuations induced by the pump. These fast oscillations have a frequency $\simeq 2\omega_p$, because the electric field couples to the staggered density $n_Q$ at second order.

As the pump fluence is increased, the CDW completely melts and the average order parameters drop to zero after the pump, but the coherent oscillations survive (now centered around zero) with a significantly larger amplitude [Fig.~\ref{fig:melting_supgap}(b)]. If we average the electronic order parameter over the fast timescale, it is roughly proportional to the phonon displacement. This can be understood from the equations of motion of the phonon coordinate, as the fast electrons follow the potential given by the lattice.
From Eqs.~(\ref{phonon_equation_ehrenfest}) and (\ref{phonon_equation_ehrenfest2}) we obtain
\begin{align}\label{lattice_motion}
\partial_t^2 x_{Q}  =-\omega_0^2 x_Q -4 g\omega_0n_Q.
\end{align}
After the pump, we can describe the order parameters as a constant plus a small oscillatory term, $x_Q=\bar{x}_Q+\delta x_Q(t)$ and $n_Q=\bar{n}_Q+\delta n_Q$, where the averages are related by $\bar{x}_Q=-(4g/\omega_0)\bar{n}_Q$. The coherent oscillations satisfy $\partial_t^2 \delta x_{Q}(t) \simeq -\Omega_{\rm AM}^2 \delta x_{Q}(t) $, which yields a ratio $\delta x_Q(t)/\delta n_Q(t)\simeq -4g\omega_0/(\omega_0^2-\Omega_{\rm AM}^2)$. This is in good agreement with the behavior in panel (a) and (b).

\begin{figure}[t]
    \centering
    \includegraphics[width=1.0\linewidth]{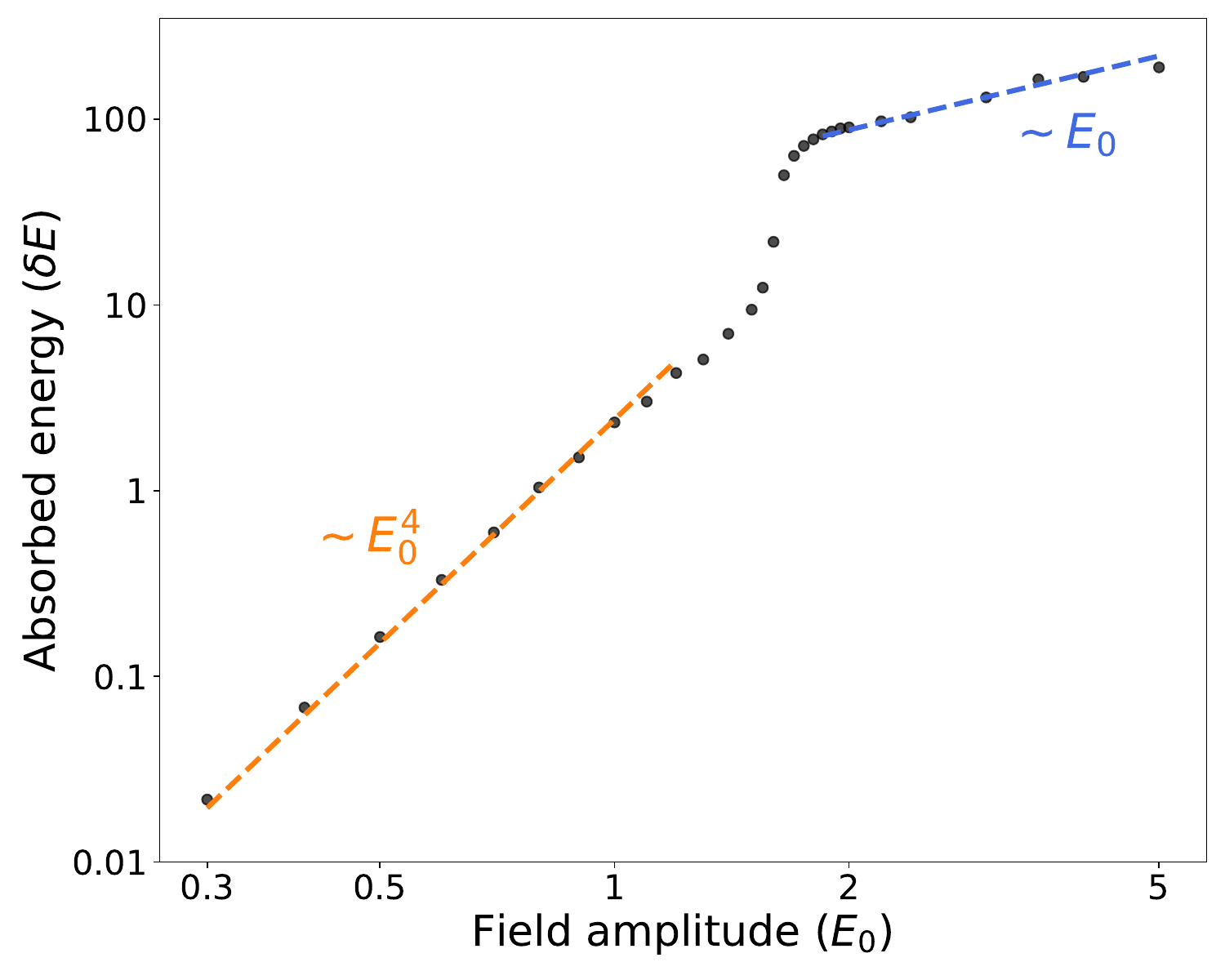}
    \caption{Log-log plot of absorbed energy $\delta E$ vs the electric field amplitude $E_0$, for a subgap pulse frequency $\omega_p = 0.75 \Delta$. The change in slope indicates a crossover from CDW melting to absorption dominated by incoherent particle-hole pairs. }
    \label{fig:energy_scaling}
\end{figure}

For even larger pump fluences [Fig.~\ref{fig:melting_supgap}(c)], the oscillations of the lattice order parameter persist, albeit somewhat less regular and with a smaller amplitude. The electronic order, however, does not follow this behavior but shows fast incoherent oscillations and remains close to zero. Because the electronic density is almost homogeneous, the phonon mode becomes effectively decoupled and the frequency of the coherent lattice oscillations reverts back to the bare phonon frequency $\omega_0$.

This change in behavior can be understood by considering the time-dependent energies. In Fig.~\ref{fig:melting_supgap}(d-f) we show the energy expectation values $\braket{H_{\rm ph}}$ and $\braket{H_{\rm el}}$ of Eqs.~(\ref{Hph}) and (\ref{Hel}), respectively,   as well as the total energy. The total energy increases during the pulse duration and remains constant afterwards. The gain in energy from the pump increases with the fluence indicating that indeed more energy is absorbed for more intense pulses. This increase in absorbed energy is the origin of the melting of the CDW, as the pump increases the energy density in the system, which can be viewed as an effective ``temperature''.

Interestingly, for weak and intermediate pump fluences [Fig.~\ref{fig:melting_supgap}(d-e)] the energy added by the optical pump is almost entirely absorbed by the lattice terms (phonons or electron-phonon coupling), while the electronic energy remains mostly flat. Even though the pump directly drives the electrons, the energy is most efficiently absorbed by the coherent electron-phonon modes that are responsible for CDW order. Hence, the absorbed energy causes melting of the order and triggers the coherent oscillations of the collective mode. This also corroborates our earlier assumption about the absence of above-gap excitations in this regime. Once the CDW is melted, the coherent electron-lattice excitations cannot efficiently absorb more energy. Instead, the excess energy in Fig.~\ref{fig:melting_supgap}(c) is absorbed by additional electronic degrees of freedom, i.e., incoherent particle-hole excitations rather than the electronic part of the collective mode. These incoherent excitations are responsible for the destruction of the coherent oscillations of the electronic order parameter for large fluences [Fig.~\ref{fig:melting_supgap}(c)].

The absorption process can be understood in more detail by considering the total absorbed energy as a function of the pulse amplitude $E_0$ shown in Fig.~\ref{fig:energy_scaling}. The graph shows an initial power-law rise of the energy $\propto E_0^4$. As the pulse has a subgap frequency, the pulse couples predominantly to the collective CDW modes rather than individual electronic states. As noted above, the electric field only couples quadratically to the staggered density $n_Q$, and the vibrational motion scales as $x_Q\propto E_0^2$, hence, the vibrational energy is quartic in the electric field. In addition, two-photon absorption creates above-gap electronic excitations, which also leads to a $\sim E_0^4$ power-law.

Above $E_0\simeq 1.5$, the energy rises much faster. This is a consequence of the collapse of the CDW order (and the electronic gap) discussed above, which means resonant electronic excitations become possible at this frequency. The high-field regime is governed by a much slower growth of the absorbed energy $\propto E_0$. This can be understood as a consequence of a saturation of the electronic occupation in the upper band, i.e., states in a certain energy window in the upper and lower band have occupation one half. The width of this energy window, which determines the absorbed energy, is given by the Wannier-Stark energy scale $\sim E$ that determines the energy difference between electrons on neighboring sites in an electric field. This crossover from a non-linear
perturbative regime to a field-driven saturation regime closely mirrors experimental observations of subgap photoexcitation in a low-dimensional CDW material~\cite{Chaves_Cerventes_arpes}.

\begin{figure}
    \centering
    \begin{overpic}[width=.9\linewidth]{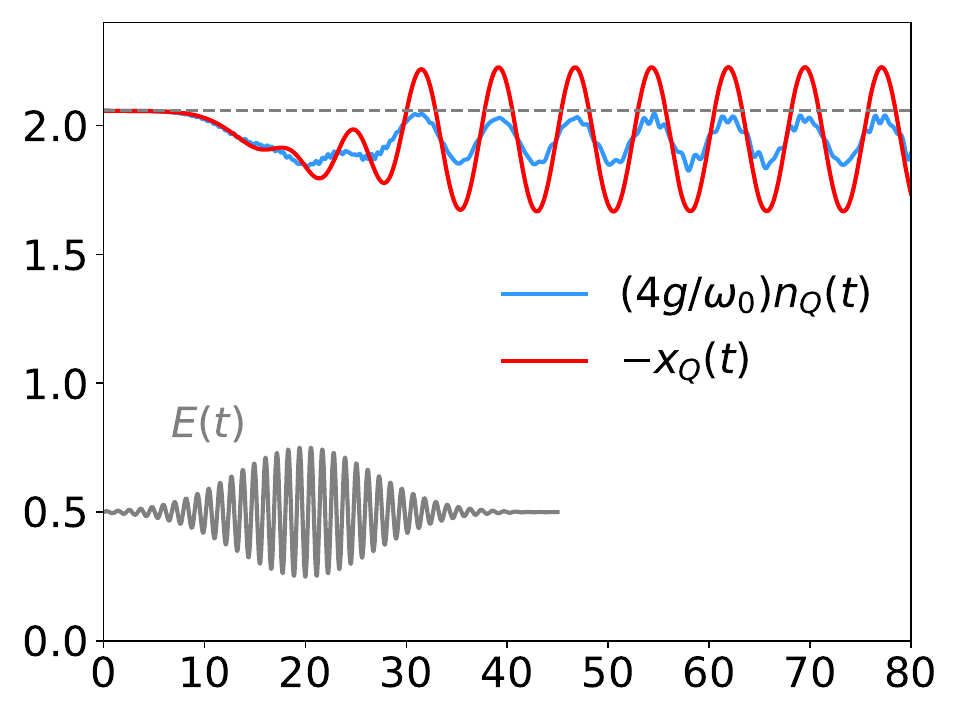}
        \put(2, 70){\makebox(0,0){(a)}}
    \end{overpic}\\
    \begin{overpic}[width=.95\linewidth]{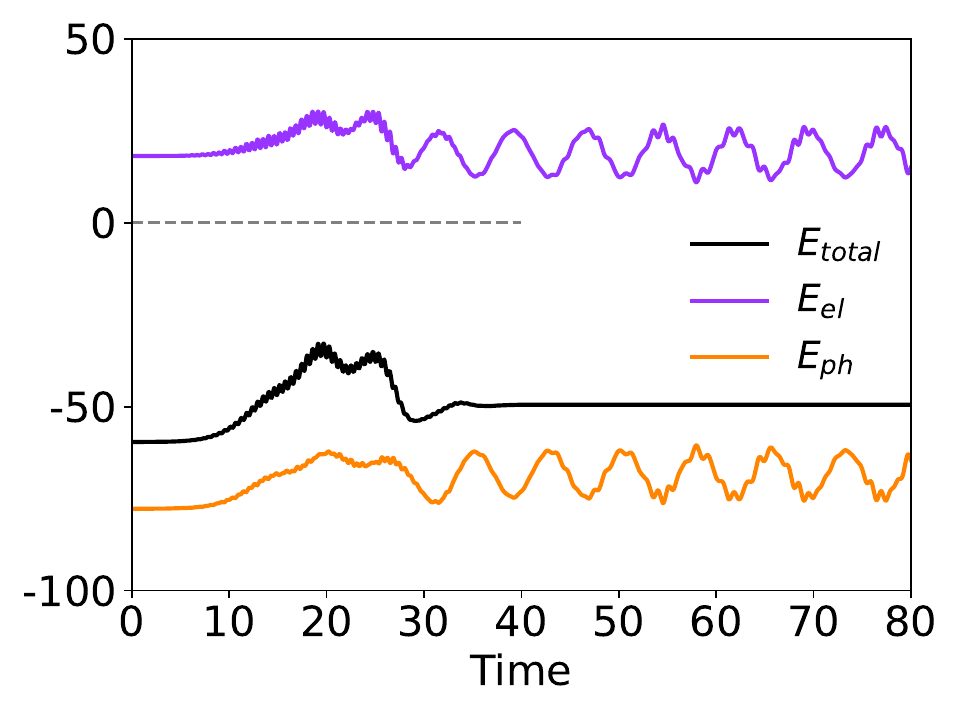}
        \put(2, 72){\makebox(0,0){(b)}}
     \end{overpic}
     \caption{Time evolution after a long pulse (profile denoted by gray line) with above-gap frequency for
    (a) the electronic and lattice order parameters, and (b) the energy expectation values. The laser pulse has the parameters $E_0 = 1.6$, $\omega_p = 1.25\Delta$, and $\sigma_p = 30/\Delta$ with a gap $\Delta = 4.46$.   }
    \label{fig:cdw_enhance}
\end{figure}

\subsection{Transient enhancement of lattice order}

The behavior of the CDW state changes dramatically for a pump frequency above the gap, as illustrated in Fig.~\ref{fig:cdw_enhance}(a). While both order parameters are initially suppressed similar to the subgap case, this suppression is followed by a partial recovery, while the pulse is still active. Remarkably, this recovery leads to coherent steady-state lattice vibrations whose maxima can exceed the initial displacement in the equilibrium CDW state. Moreover, the time-averaged electronic and lattice order parameters are only slightly lower than before the pulse. We emphasize that the pulse is not a weak perturbation. Comparing this case to the one in Fig.~\ref{fig:melting_supgap}(a), which led to considerable suppression of the order, we note that the electric field amplitude is comparable, the pulse duration is somewhat longer, and the absorption is expected to be more efficient due to resonant excitations of electronic transitions across the gap. Nevertheless, the optical excitation does not lead to a melting of the order, but instead to a transient enhancement of the coherent lattice mode.

\begin{figure}[t]
    \begin{overpic}[width=0.95\linewidth]{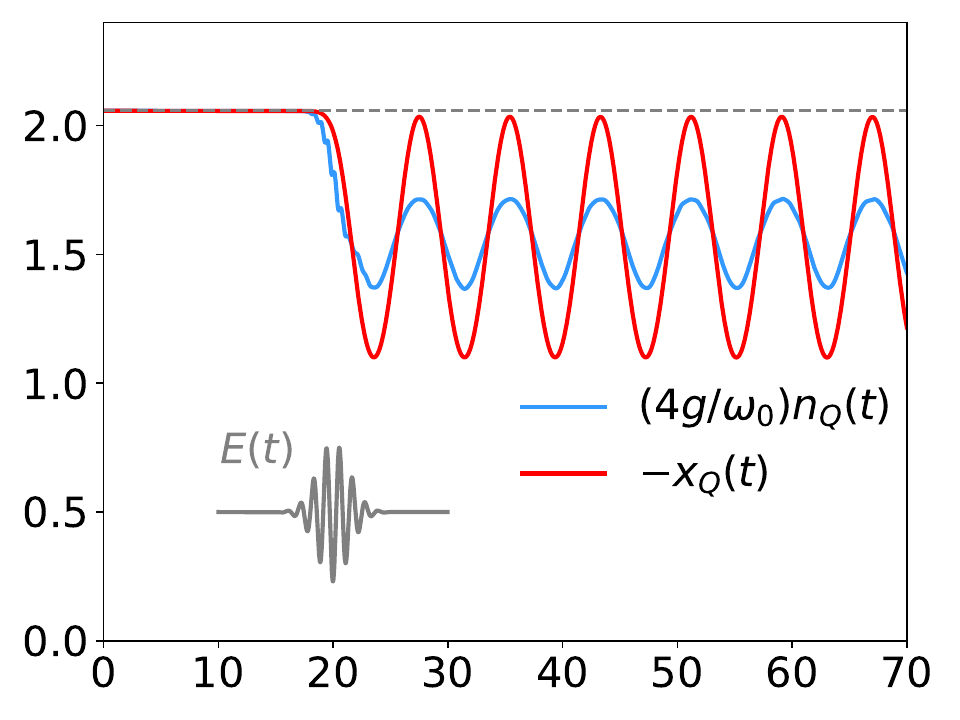}
        \put(2, 70){\makebox(0,0){(a)}}
    \end{overpic}\\
    \begin{overpic}[width=0.95\linewidth]{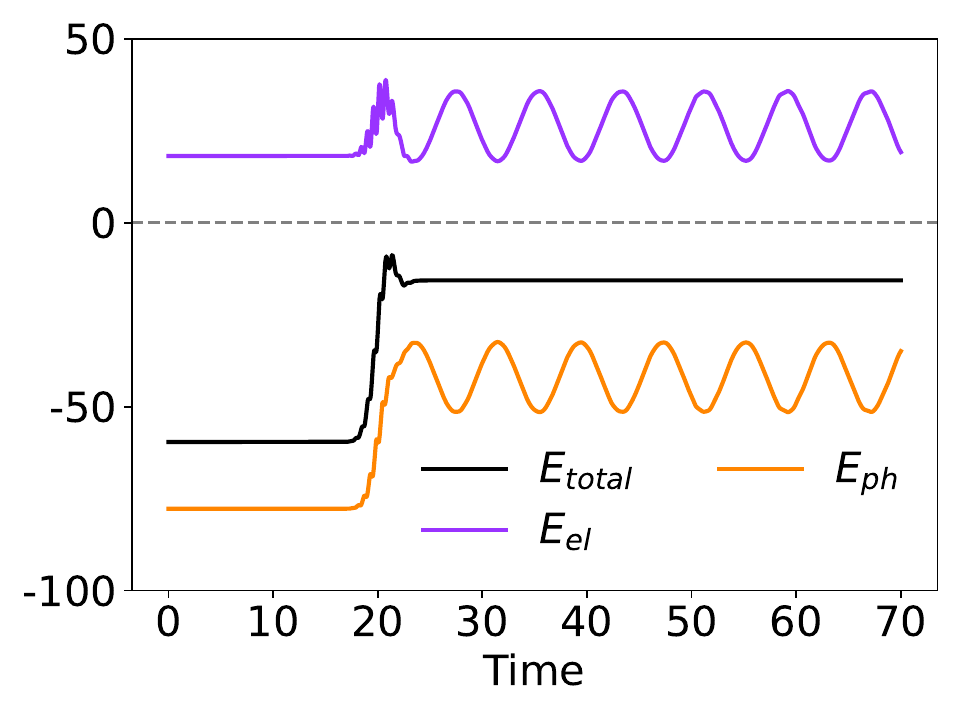}
        \put(2, 70){\makebox(0,0){(b)}}
    \end{overpic}
    \caption{Time evolution after a short pulse (profile denoted by gray line) with above-gap frequency for
    (a) the electronic and lattice order parameters, and (b) the energy expectation values. The laser pulse has the parameters $E_0 = 1.6$, $\omega_p = 1.25\Delta$, and $\sigma_p = 2\pi/\Delta$ with  a gap $\Delta = 4.46$.
    }
\label{fig:melting_above_gap}
\end{figure}

Looking at the time-dependent energy expectation values in Fig.~\ref{fig:cdw_enhance}(b), we notice the initial rise in total energy followed by a decrease, such that the total absorbed energy after the pulse is only moderately higher than in the initial state. This behavior causes the recovery of the CDW order visible in panel (a). The nonmonotonous behavior of the energy can be traced back to the resonant excitation of electronic particle-hole pairs above the gap. Because the pulse duration is long enough, the resonant states perform Rabi oscillations and the population of the conduction band first rises and then falls again before the pulse has completely passed. This excitation mechanism is in marked contrast to a subgap pulse, where a direct coupling to the CDW order rather than incoherent particle-hole pairs is dominant.

Electronic above-gap excitations are also responsible for the fact that the electronic order parameter is not transiently enhanced above its equilibrium value. Indeed, Fig.~\ref{fig:cdw_enhance}(a) and (b) exhibit a smaller ratio $\delta n_Q/\delta x_Q$ than Fig.~\ref{fig:melting_supgap}(a), i.e., the coherent oscillations of the electronic order parameter are suppressed compared to those of the lattice displacement. An intuitive way of understanding this observation is the polaron drag force on the electrons. Because polaron dressing hybridizes the electronic and lattice degrees of freedom, the mechanical restoring force acting on the displaced atoms is partially transferred to the electrons, impeding their motion (see Ref.~\onlinecite{Cotlet2019} for a manifestation of this phenomenon in a different context). This effect is more prominent for above-gap pumping because the excited carriers oscillate out of phase with the lattice. Another manifestation of the polaron drag is the coherent oscillations of the electronic energy in Fig.~\ref{fig:cdw_enhance}(b), in contrast to, e.g., Fig.~\ref{fig:melting_supgap}(e). Here, the incoherent electron-hole pairs described by $\braket{H_{\rm el}}$ experience an oscillatory drag force induced by the atomic motion via the polaronic dressing.

\begin{figure*}[t]
\centering
    \begin{overpic}[width=.31\linewidth]{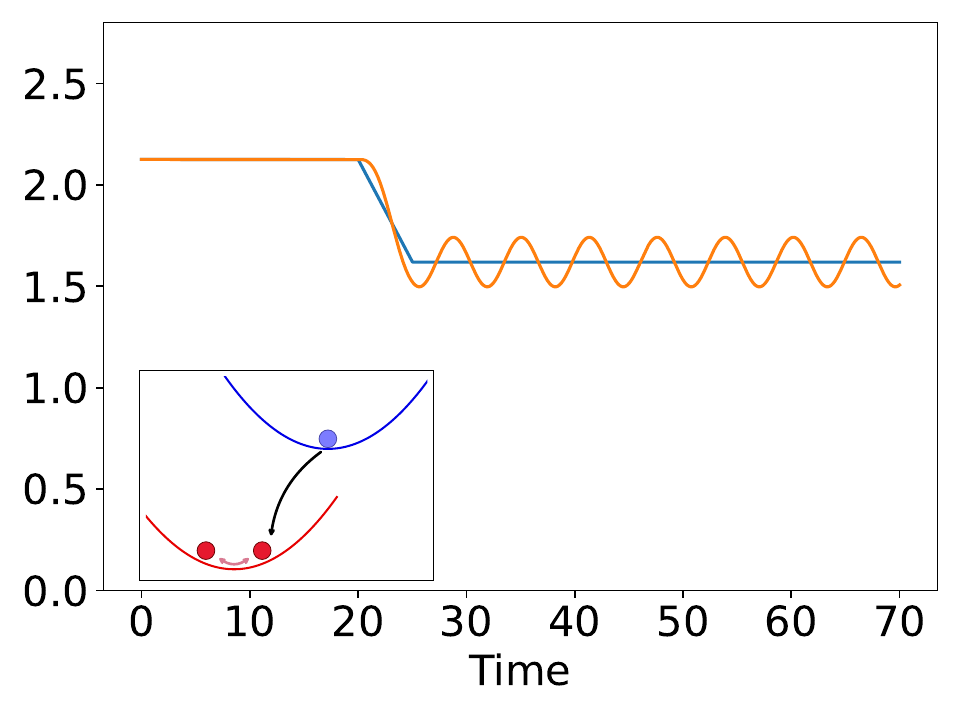}
        \put(-8,68){(a)}
    \end{overpic}
    \hspace{1em}
    \begin{overpic}[width=.31\linewidth]{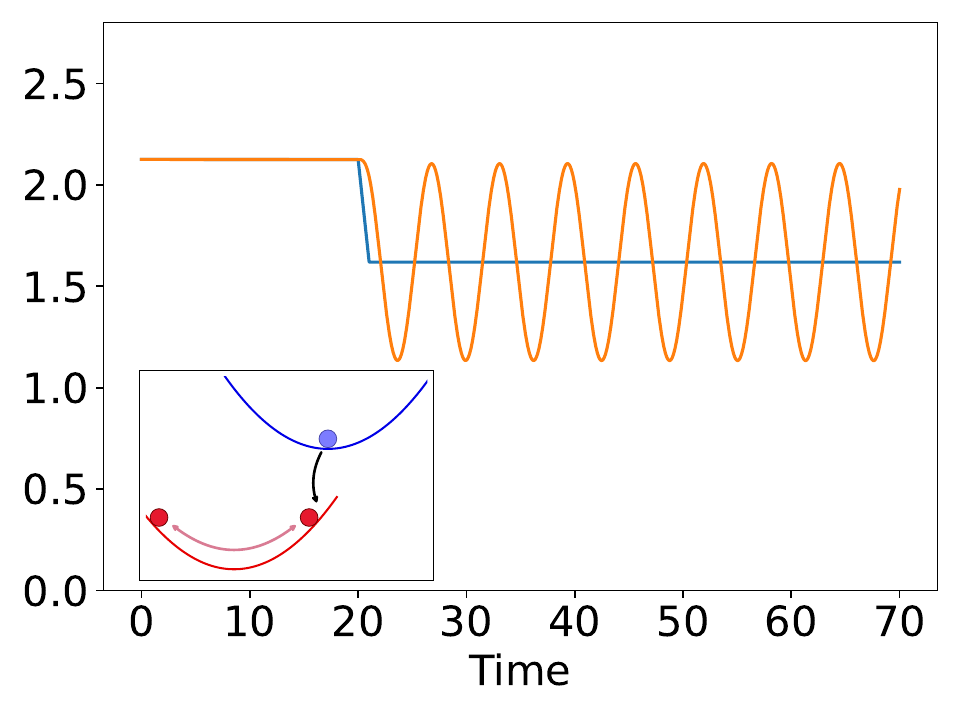}
        \put(-8,68){(b)}
    \end{overpic}
    \hspace{1em}
    \begin{overpic}[width=.31\linewidth]{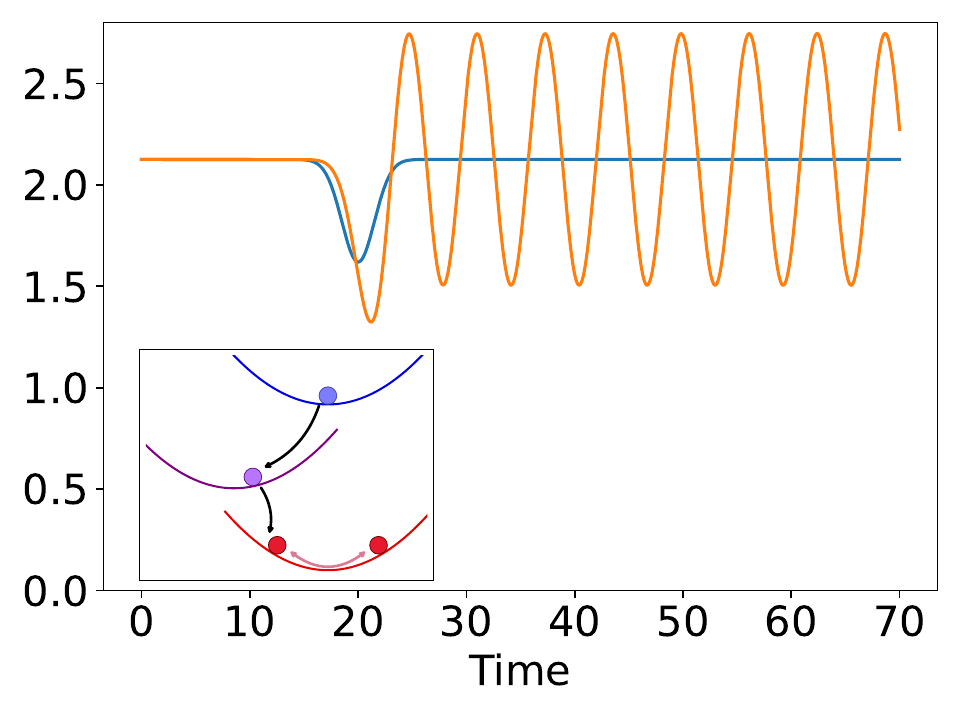}
        \put(-8,68){(c)}
    \end{overpic}
\caption{Lattice displacement $x_Q$ (orange line) obtained from the solution of the semiclassical model in Eq.~(\ref{lattice_motion}). The electronic density has a different time dependence in (a-c) corresponding to the blue line. The insets show schematics of the evolution of the order parameter after (a) a slow displacive quench, (b) a fast displacive quench, and (c) a fast impulsive quench. }
\label{fig:impulsive_displacive}
\end{figure*}

One can also understand the reduced ratio of electronic and lattice oscillations, $\delta n_Q / \delta x_Q \simeq -(\omega_0^2 - \Omega_{\rm AM}^2)/(4g\omega_0)$, as a consequence of a slight hardening of the amplitude-mode frequency $\Omega_{\rm AM}$ towards $\omega_0$. We can obtain an estimate for $\Omega_{\rm AM}$ from Eq.~(\ref{lattice_motion}) together with the linearized equation of motion for the staggered electronic density, $\partial_t^2 \delta n_Q \simeq -\Omega_{\rm el}^2 \delta n_Q - \kappa_{\rm el} \delta x_Q$, where $\Omega_{\rm el}$ is the effective electronic restoring frequency and $\kappa_{\rm el}$ quantifies the lattice-induced driving force on the electrons (see App.~\ref{appB} for details). Together, both equations yield $\Omega_{\rm AM}^2\simeq\omega_0^2-4g\omega_0\kappa_{\rm el}/(\Omega_{\rm el}^2-\omega_0^2)$ for $\Omega_{\rm el}>\omega_0$.  Above-gap pumping reduces the population imbalance between the valence and conduction bands, and because the staggered lattice potential pulls electrons in the two bands in opposite directions, their responses partially cancel, thereby reducing $\kappa_{\rm el}$. Moreover, the lattice forces act as an additional restoring force on the electrons through polaron drag, hardening $\Omega_{\rm el}$. Hence, both effects increase $\Omega_{\rm AM}$.

The dynamical amplification of the lattice order parameter discussed above can be observed over a range of pump frequencies and amplitudes. However, a crucial condition for this enhancement of the displacement is a nonmonotonous energy as a function of time, which we have identified as a consequence of Rabi oscillations during a sufficiently long pulse.
To corroborate this statement, we show the time evolution in
Fig.~\ref{fig:melting_above_gap} for the same parameters as in Fig.~\ref{fig:cdw_enhance}, but for a considerably shorter pulse duration. In this case the electronic order is melted and does not recover [panel (a)] and consequently there is no enhancement of the lattice displacement. The total energy shown in Fig.~\ref{fig:melting_above_gap}(b) increases, but the pulse has passed before the occupation of the conduction band is large enough to cause stimulated emission and a decrease of the absorbed energy as in the Rabi cycle.

We can understand the distinctive behavior of the three scenarios shown in Figs.~\ref{fig:melting_supgap}, \ref{fig:cdw_enhance}, and \ref{fig:melting_above_gap} in more detail in terms of the semiclassical dynamics of the lattice order parameter $x_Q$ given by  Eq.~(\ref{lattice_motion}) (we here ignore the polaron drag force for simplicity). The order parameter can be pictured as a particle initially in a minimum  of a quadratic potential well at $x_Q^{\rm min}=-4gn_Q/\omega_0$. The pulse in Fig.~\ref{fig:melting_supgap}(a) leads to a partial melting of the electronic order, which reduces $n_Q$ and therefore shifts the minimum of the potential for $x_Q$. Figure~\ref{fig:impulsive_displacive}(a) shows the evolution of $x_Q$ (orange line) according to Eq.~(\ref{lattice_motion}) for a gradual shift of the potential minimum  by reducing $n_Q$ (blue line). The result qualitatively reproduces the behavior of $x_Q$ in Fig.~\ref{fig:melting_supgap}(a). The particle follows the potential minimum and performs small-amplitude oscillations around the new equilibrium position.

By contrast, the melting of the electronic order in Fig.~\ref{fig:melting_above_gap}(a) occurs much more rapidly because of resonant absorption. In this case, we see coherent oscillation of $x_Q$ with much higher amplitude. This can again be reproduced using Eq.~(\ref{lattice_motion}) by assuming a more rapid reduction of $n_Q$ (see Fig.~\ref{fig:impulsive_displacive}(b)). In this case, the potential minimum is shifted more quickly, akin to displacive dynamics \cite{coherent_phonons_DECP,Dresselhaus_coherant_phonon}, and the particle has no time to follow. It performs large-amplitude oscillations around the new minimum, whose maxima reach the initial position. Finally, we can also consider the situation of the partial melting and revival of the electronic order in Fig.~\ref{fig:cdw_enhance}(a). The corresponding semiclassical result is shown in Fig.~\ref{fig:impulsive_displacive}(c), where $n_Q$ is suppressed and then restored, which results in impulsive dynamics of the potential \cite{merlin1997generating_impulsive}. Because the particle gains kinetic energy during the transient shift before the potential snaps back, $x_Q$ performs oscillations around its final minimum whose maxima can exceed its initial position.

\section{Discussion}\label{sec:discussion}

In summary, we have studied the ultrafast dynamics of a two-dimensional Peierls-type CDW insulator after an optical excitation using a time-dependent non-Gaussian variational ansatz. Combining a generalized polaron transformation with a Gaussian state, our approach is able to describe the time evolution of the full electron-phonon system beyond standard mean-field approximations~\cite{Jansen2020,TenBrink2022,PhysRevB.101.035134}.
By using polarons as elementary excitations we have included a coherent interaction between the electrons and the lattice that goes beyond a direct coupling of order parameters like in a time-dependent Ginzburg-Landau theory. Indeed, our results imply that the coupled order-parameter dynamics can exhibit signatures of polaron drag forces~\cite{Cotlet2019}, which is a distinctive feature of our method. Our approach also allowed us to distinguish the effects of the light pulse in different regimes, such as a direct coupling to the electronic order parameter vs. resonant excitation of particle-hole pairs in agreement with experimental observations in quasi-one-dimensional CDW systems~\cite{Chaves_Cerventes_arpes}.

In particular, our results show that a rapid suppression followed by a partial recovery of the electronic order faster than the phonon timescale acts as an impulsive drive on the lattice potential, amplifying the coherent lattice oscillations beyond their equilibrium displacement. This can be compared with ultrafast x-ray diffraction experiments on elemental Chromium~\cite{Singer_at_al}, where the interplay of rapid electronic recovery channels launches impulsive coherent oscillations that transiently enhance the CDW lattice distortion above its equilibrium value.  By contrast, when the electronic recovery is absent, the lattice undergoes standard displacive melting oscillations around a suppressed minimum, consistent with ultrafast structural measurements in prototypical Peierls systems such as $\mathrm{K}_{0.3}\mathrm{MoO}_3$~\cite{Huber2014}. Unlike purely electronic models of photoinduced charge-order switching and melting~\cite{PhysRevB.97.155136}, here the transient electronic recovery acts through the electron-phonon coupling to impulsively drive and amplify the structural order parameter.

Finally, we note several natural extensions of our present approach. Incorporating dissipation via open-system extensions of non-Gaussian variational states~\cite{Bond2024} and allowing for spatially inhomogeneous textures would enable one to study the interplay between coherent amplification, electronic dephasing, topological defects, and photoinduced pattern formation during CDW melting and thermalization~\cite{topological_defects_nature_physics,yang2025photoinduced,PhysRevLett.130.146901}. Furthermore, because the non-Gaussian variational states of the Holstein model naturally accommodate pairing correlations~\cite{Shi2018}, our framework is well suited to capture the ultrafast competition between superconducting and CDW orders~\cite{Wandel2022,Sentef2017}, enabling the simulation of light-induced phase transitions beyond mean-field dynamics.

\section{Acknowledgment}
We acknowledge support by the Deutsche Forschungsgemeinschaft (DFG, German Research Foundation) for financial support via CRC-TRR 288-422213477 (Project No. B09).

\appendix

\section{Non-Gaussian Variational Framework}\label{appendixA}

The family of non-Gaussian states employed for the study of the Holstein model~\cite{Shi2018} is written as
\begin{align}
    \ket{\Psi\{\lambda, \Delta_R, \Gamma_R, \Gamma_m\}} = U_{S}\ket{\psi_{p}\{\Delta_R, \Gamma_R\}}\ket{\psi_{e}(\Gamma_m)},
\end{align}
where $\Delta_R, \Gamma_R$, and $\Gamma_m$ parametrize the Gaussian part of the wave-function $\ket{\psi_{\mathrm{GS}}} = \ket{\psi_{p}\{\Delta_R, \Gamma_R\}}\ket{\psi_{e}(\Gamma_m)}$, and $U_{S}$ is the non-Gaussian unitary matrix which captures the electron-phonon entanglement between phonons and electrons via $U_{S} = e^{-iS}$, with
\begin{align}
    S = -\sum_{i j, \sigma} \lambda_{ij} p_i c^{\dagger}_{j \sigma} c_{j \sigma}.
\end{align}
Here $x_i = (b_i + b_i^\dagger)$, $p_i = i(b_i^\dagger - b_i)$, and $\lambda_{ij}$ is spin-symmetric as in Eq.~\eqref{NG-transformation}. The Gaussian state $\ket{\psi_{\mathrm{GS}}} = \ket{\psi_p} \ket{\psi_e}$ is a direct product of a phononic squeezed-coherent state $\ket{\psi_p}$ and an electronic Gaussian state $\ket{\psi_e}$~\cite{Shi2018}, uniquely characterized by the real displacement vector $\Delta_R = (\Delta^x_R, \Delta^p_R)= (\langle x \rangle_{\mathrm{GS}}, \langle p \rangle_{\mathrm{GS}})$, the phononic covariance matrix $(\Gamma_R)_{ij} = \frac{1}{2} \langle \{ \delta R_i, \delta R_j \} \rangle_{\mathrm{GS}} \equiv (S_R S^T_R)_{ij}$ with $R = (x_1, \cdots, x_N, p_1, \cdots, p_N)^T$ and $\delta R_i = R_i - \langle R_i\rangle_{\mathrm{GS}}$, and the electronic covariance matrix $(\Gamma_m)_{ij} = \frac{1}{2}\langle [A_i, A_j] \rangle_{\mathrm{GS}} \equiv (U_m \Omega U^T_m)_{ij}$, where $A_i$ are Majorana operators, $\Omega = \begin{pmatrix} 0 & \mathrm{I}_{N} \\ -\mathrm{I}_{N} & 0 \end{pmatrix}$, and $U_m$ is an orthogonal matrix.

The phonon and electron creation operators in the transformed frame are
\begin{align}\label{rotated_phonon_and_electron_anhilation_operator}
    \tilde{b}^{\dagger}_{i} &= U_S^\dagger b^{\dagger}_{i} U_S = b^{\dagger}_{i} - \sum_{m \sigma} \lambda_{im} c^{\dagger}_{m \sigma} c_{m \sigma}, \nonumber \\
    \tilde{c}^{\dagger}_{i\sigma} &= U_S^\dagger c^{\dagger}_{i\sigma} U_S = \exp\Bigl(-i \sum_{k} p_k \lambda_{ki} \Bigr) c_{i\sigma}^{\dagger}.
\end{align}
The physical (non-Gaussian) and Gaussian expectation values are related as follows:
\begin{align}\label{Gaussian_and_non-Gaussian_expectation_values}
    \langle x_i \rangle &= \Delta^x_i - 2 \sum_{j \sigma} \lambda_{ij} n_{j \sigma}, \nonumber \\
    \langle p_i \rangle &= \Delta^p_i.
\end{align}
From Eq.~\eqref{rotated_phonon_and_electron_anhilation_operator}, the expectation values of electron density, $n_{i \sigma}$, remain the same for both Gaussian and non-Gaussian states, and can be obtained directly from the electronic covariance matrix $\Gamma_m$. However, the electron-correlation matrix acquires polaronic dressing,
\begin{align}\label{eq:polaron_dressing}
    \langle c^{\dagger}_{i\sigma} c_{j\sigma} \rangle = \exp \left({-\frac{1}{2} \Lambda_{k, ij} \Gamma^{p}_{k, l} \Lambda_{l, ij}} \right) \langle c^{\dagger}_{i\sigma} c_{j\sigma} \rangle_{\mathrm{GS}},
\end{align}
where $\Lambda_{l, ij} = (\lambda_{li} - \lambda_{lj})$, and repeated indices are summed over.

\subsection{Non-Gaussian imaginary-time-evolution}

The imaginary-time equations of motion (see Sec.~2.1.1 and Appendix~E of Ref.~\cite{Shi2018} for details and derivation) are given by
\begin{align}\label{EOM_Gaussian}
&\partial_{\tau} \Delta_{R}= -\Gamma_{R} h_{\Delta} - i \Omega O_{\Delta}, \nonumber \\
&\partial_{\tau} \Gamma_{R} = \Omega^{T} h_{R} \Omega - \Gamma_{R} h_{R} \Gamma_{R} + i \Gamma_{R} O_{R} \Omega - i \Omega O_{R} \Gamma_{R}, \nonumber \\
&\partial_{\tau} \Gamma_{m} = -h_{m} - \Gamma_{m} h_{m} \Gamma_{m} + i[\Gamma_{m}, O_{m}],
\end{align}
where the matrices $\{ h_\Delta, h_R, h_m\}$ and $\{O_\Delta, O_R, O_m \}$ are obtained by taking functional derivatives of the energy expectation value $E = \bra{\Psi}H\ket{\Psi}$ and $\langle O\rangle_{\mathrm{GS}} = \langle U_S^\dagger \partial_{\tau} U_S\rangle_{\mathrm{GS}} = -i \sum_{i j, \sigma}\left\langle p_{i}\right\rangle_{\mathrm{GS}} \partial_{\tau} \lambda_{ij}\left\langle c_{j \sigma}^{\dagger} c_{j \sigma}\right\rangle_{\mathrm{GS}}$ with respect to the Gaussian parameters $\{\Delta_R, \Gamma_R, \Gamma_m\}$~\cite{Shi2018}.

Decomposing the displacement vector into its position and momentum components $\Delta_R = (\Delta^x, \Delta^p)$, the corresponding matrix $h_\Delta$ can be written in block form as
\begin{align}\label{h_delta_explict}
    h_\Delta = \begin{pmatrix}
        \omega_0 \Delta^x_i + 2 \tilde{g}_{i j} n_{j\sigma} \\
        \omega_0 \Delta^p_{i} + 2i \Lambda_{i, j'j} \bar{t}_{j'j} \langle c^{\dagger}_{j' \sigma}c_{j\sigma} \rangle
    \end{pmatrix},
\end{align}
where the site index $i$ runs over all $N$ lattice sites in each block, repeated site and spin indices are summed over, $\tilde{g}_{ij} = g\delta_{ij} - \omega_0 \lambda_{ij}$ is the renormalized coupling from Eq.~\eqref{Hph}, and $\bar{t}_{ij} = \langle \tilde{t}_{ij} \rangle_{\mathrm{GS}}$ is the Gaussian expectation value of the dressed hopping in Eq.~\eqref{hopping_amplitude}. The matrix $h_R$ has the block structure
\begin{align}
(h_R)_{l,l'}=
    \begin{pmatrix}
    \omega_0\mathrm{I}_N & 0\\
    0 & \omega_0\mathrm{I}_N + k_{l,l'}
    \end{pmatrix},
\end{align}
where $k_{l,l'}=2\sum_{ij,\sigma} \bar{t}_{ij} \langle c_{i\sigma}^\dagger c_{j\sigma}\rangle_{\mathrm{GS}} \Lambda_{l,ij} \Lambda_{l',ij}$.

The fermionic matrix $h_m$ is given by
\begin{equation}\label{eq:h_m_explicit}
h_m = \frac{-i}{2}
\left[
    \begin{array}{c|c}
    \mathcal{E}-\mathcal{E}^{T}+\boldsymbol{\Delta}+\boldsymbol{\Delta}^\dagger
    &
    i(\mathcal{E}+\mathcal{E}^{T}-\boldsymbol{\Delta}+\boldsymbol{\Delta}^\dagger)
    \\ \hline
    -i(\mathcal{E}+\mathcal{E}^{T}+\boldsymbol{\Delta}-\boldsymbol{\Delta}^\dagger)
    &
    \mathcal{E}-\mathcal{E}^{T}-\boldsymbol{\Delta}-\boldsymbol{\Delta}^\dagger
    \end{array}
\right],
\end{equation}
where the $2N \times 2N$ matrices $\mathcal{E}$ and $\boldsymbol{\Delta}$ are defined by
\begin{align}\label{elements_of_h_m}
    \mathcal{E}_{i s_1, js_2} &= -\bar{t}_{ij} \delta_{s_1, s_2} - \tilde{\mu}_{i s_1} \delta_{i j}\delta_{s_1, s_2} - V^{e}_{ij} \langle c^{\dagger}_{js_2} c_{is_1} \rangle_{\mathrm{GS}}, \nonumber \\
    \tilde{\mu}_{i s_1} & = \mu - \sum_{l} \Delta^x_{l} \tilde{g}_{l, i} - 2\sum_{j' s'_2} V^{e}_{ij'} n_{j' s'_2}, \nonumber \\
    \boldsymbol{\Delta}_{i s_1, js_2} & = 2V^{e}_{ij} \langle c_{js_2} c_{is_1} \rangle_{\mathrm{GS}},
\end{align}
with $V^e_{ij} = \omega_0 \sum_l \lambda_{li}\lambda_{lj} - g\lambda_{ij} - g\lambda_{ji}$.

The equation of motion for the imaginary-time-evolution of the non-Gaussian parameter matrix $\lambda_{ij}$ is written as
\begin{align}\label{EOM_nonGaussian}
&\sum_{k s} \partial_{\tau} \lambda_{ik}\left\langle c_{k s}^{\dagger} c_{k s} c_{j \sigma}^{\dagger} c_{j \sigma}\right\rangle_{c} \nonumber \\
& = \frac{i}{2} \sum_{i^{\prime} j^{\prime} k s}\left(\Gamma_{R}\right)_{i i^{\prime}} w_{i^{\prime}, j^{\prime} k} \bar{t}_{j^{\prime} k}\left\langle\left\{c_{j \sigma}^{\dagger} c_{j \sigma}, c_{j^{\prime} s}^{\dagger} c_{k s}\right\}\right\rangle_{c}  \nonumber \\
&\quad -\sum_{i^{\prime} k} \Omega_{i i^{\prime}} w_{i^{\prime}, j k} \operatorname{Re}\left(\bar{t}_{j k}\left\langle c_{j \sigma}^{\dagger} c_{k \sigma}\right\rangle_{\mathrm{GS}}\right) \nonumber \\
& \quad +\sum_{i^{\prime} k s}\left(\Gamma_{R}\right)_{i i^{\prime}} \tilde{g}_{i^{\prime}, k}\left\langle c_{k s}^{\dagger} c_{k s} c_{j \sigma}^{\dagger} c_{j \sigma}\right\rangle_{c},
\end{align}
where $w_{k, ij} =\left(0_{N \times 2 N^{2}}, \Lambda_{k, ij}\right)^{T}$ and $\langle \rangle_c$ denotes connected correlations with respect to the Gaussian part, $\mathcal{C}_{is, j \sigma} = \langle c^{\dagger}_{is} c_{is} c^{\dagger}_{j \sigma} c_{j\sigma} \rangle_{c} = \langle c^{\dagger}_{is} c_{is} c^{\dagger}_{j \sigma} c_{j\sigma} \rangle_{\mathrm{GS}} - \langle c^{\dagger}_{is} c_{is}\rangle_{\mathrm{GS}} \langle c^{\dagger}_{j \sigma} c_{j\sigma}\rangle_{\mathrm{GS}}$. At each imaginary-time step, we first solve Eq.~\eqref{EOM_nonGaussian} to obtain $\partial_{\tau}\lambda_{ij}$, which is then used in $\langle O\rangle_{\mathrm{GS}}$ to determine the evolution of the Gaussian variational parameters according to Eq.~\eqref{EOM_Gaussian}.

We start the imaginary-time evolution with physical parameters: real displacement vector $\Delta_R$, and covariance matrices initialized as $\Gamma_R = S_R S_R^T$ and $\Gamma_m = U_m \Omega U^T_m$, where $S_R$ is a symplectic matrix and $U_m$ is an orthogonal matrix. Because a randomly chosen $S_R$ can give large entries of $\Gamma_R$ that slow down convergence, we restrict the absolute value of each element of the initial $\Gamma_R$ to remain below a prescribed cutoff (taken to be $20$ in present simulations).

We employ an adaptive time-step scheme to ensure numerical stability while maintaining efficient convergence. Convergence is determined by requiring that both the energy and relevant correlation functions no longer change within the desired numerical tolerance, with the relation $-\langle x_i\rangle = (2g/\omega_0)n_i$ (where $n_i = \sum_\sigma n_{i\sigma}$ is the total local density) providing an independent check of convergence to the CDW ground state. Because imaginary-time evolution can get trapped in local energy minima at small phonon frequencies, we adopt an established adiabatic cooling protocol~\cite{PhysRevResearch.2.043258}. Specifically, we initialize the simulation at $\omega_0 = 10$ and evolve briefly before incrementally reducing $\omega_0$ down to $\omega_0 = 1$ in several steps while keeping the dimensionless coupling $\gamma$ constant.

To obtain $\partial_\tau\lambda_{ij}$, Eq.~\eqref{EOM_nonGaussian} must be solved by inverting the connected density-density correlation matrix $\langle c_{ks}^{\dagger}c_{ks}c_{j\sigma}^{\dagger}c_{j\sigma}\rangle_c$. Because this matrix can become ill-conditioned due to small eigenvalues, we use either a QR decomposition or a pseudo-inverse to solve the corresponding linear system, suppressing updates along poorly conditioned directions while allowing the remaining components of $\lambda_{ij}$ to evolve.

\subsection{Gaussian real-time-evolution}

Projecting the Schr\"odinger equation onto the Gaussian state manifold yields the real-time equations of motion for the Gaussian parameters:
\begin{align}\label{eq:Real_time_equations_of_motion}
    \partial_{t}\Delta_{R} &= \Omega h_{\Delta}, \nonumber \\
    \partial_{t}\Gamma_R &= \Omega h_{R} \Gamma_R - \Gamma_R h_{R }\Omega, \nonumber \\
    \partial_{t}\Gamma_m  &= [h_{m}, \Gamma_m].
\end{align}
Within our approximation ($d_t \lambda = 0$), the matrices $\{ h_\Delta, h_R, h_m \}$ are evaluated using the non-Gaussian parameter fixed at its ground-state value ($\lambda=\lambda_{\mathrm{gs}}$).

The equations of motion of phonon displacement and momentum can be obtained by combining $h_\Delta$ from Eq.~\eqref{h_delta_explict}, the relation connecting expectation values with respect to the Gaussian and full non-Gaussian states, Eq.~\eqref{Gaussian_and_non-Gaussian_expectation_values}, and imposing the continuity equation,
\begin{align}
\partial_t \langle c^\dagger_{n\sigma}c_{n\sigma}\rangle - 2\operatorname{Im}\sum_{m} \bar{t}_{nm} \langle c^\dagger_{n\sigma}c_{m\sigma} \rangle = 0.
\end{align}
This yields the equations of motion of the phonon order parameter in Eqs.~\eqref{phonon_equation_ehrenfest}--\eqref{phonon_equation_ehrenfest2}.

\section{Effective Equation of Motion for the Staggered Electronic Density}
\label{appB}

To obtain the linearized equation of motion for $n_Q$ after the pump pulse, we evaluate its first and second time derivatives under $\tilde{H} = H_{\rm ph} + H_{\rm el}$ in the local polaron limit $\lambda_{ij} = \lambda\delta_{ij}$. Because $n_Q$ commutes with $H_{\rm ph}$ and the interaction terms in $H_{\rm el}$, its first time derivative yields the staggered electronic current,
\begin{align}\label{app_dnQ}
\partial_t n_Q = \braket{\hat{J}_Q} = \frac{i}{2N} \sum_{ij,\sigma} \big(e^{-i\mathbf{Q}\cdot\mathbf{r}_i} - e^{-i\mathbf{Q}\cdot\mathbf{r}_j}\big) \braket{\tilde{t}_{ij} c^\dagger_{i\sigma} c_{j\sigma}},
\end{align}
where $\tilde{t}_{ij} = t_{ij} \exp[i\lambda(\hat{p}_i - \hat{p}_j)]
$ is dressed by the phonon momentum $\hat{p}_i = i(b_i^\dagger-b_i)$.

Differentiating Eq.~(\ref{app_dnQ}) a second time, $\partial_t^2 n_Q = i\braket{[H_{\rm el} + H_{\rm ph}, \hat{J}_Q]}$, we obtain electronic and lattice-potential terms (from commuting with the fermionic operators) plus the dynamical polaron drag force $F_{\rm drag}(t)$ arising from the time derivative of the phonon dressing inside $\tilde{t}_{ij}$:
\begin{align}\label{app_d2nQ}
\partial_t^2 n_Q &= -\frac{1}{2N}\sum_{\mathbf{k},\sigma} \big(\tilde{\varepsilon}_{\mathbf{k}+\mathbf{Q}} - \tilde{\varepsilon}_{\mathbf{k}}\big)^2 \braket{c^\dagger_{\mathbf{k}+\mathbf{Q},\sigma} c_{\mathbf{k},\sigma}} \nonumber \\
&+ \frac{1}{N} \sum_{\mathbf{k},\sigma} \tilde{\varepsilon}_{\mathbf{k}} \big(\braket{n_{\mathbf{k},\sigma}} - \braket{n_{\mathbf{k}+\mathbf{Q},\sigma}}\big) \big( \tilde{g} x_Q - 2\omega_0\lambda^2 n_Q \big)\notag\\
&+ F_{\rm drag}(t),
\end{align}
where $\tilde{\varepsilon}_{\mathbf{k}}(t) = -2\braket{\tilde{t}_{ij}(t)}(\cos k_x + \cos k_y)$ is the renormalized electronic dispersion. The drag term originates from $\partial_t \tilde{t}_{ij} = (i\lambda/2) \{ \partial_t \hat{p}_i - \partial_t \hat{p}_j, \, \tilde{t}_{ij} \}$, which shows that it represents a force on the electrons proportional to the mechanical force $\partial_t \hat{p}_i$ acting on the atoms.

Linearizing Eq.~(\ref{app_d2nQ}) for small oscillations $\delta x_Q(t)$ and $\delta n_Q(t)$ around the post-pump state yields the effective harmonic equation used in the main text,
\begin{align}\label{app_linearized_nQ}
\partial_t^2 \delta n_Q \simeq -\Omega_{\rm el}^2 \delta n_Q - \kappa_{\rm el} \delta x_Q,
\end{align}
with force constant $\kappa_{\rm el} = \tilde{g}\chi_0 + \kappa_{\rm drag}$ and effective electronic frequency $\Omega_{\rm el}^2 = \Omega_{\rm kin}^2 - 2\omega_0\lambda^2 \chi_0 + \Sigma_{\rm drag}$. Here, $\chi_0 = -(1/N) \sum_{\mathbf{k},\sigma} \tilde{\varepsilon}_{\mathbf{k}} (\braket{n_{\mathbf{k},\sigma}} - \braket{n_{\mathbf{k}+\mathbf{Q},\sigma}})$ characterizes the electronic density response, $\Omega_{\rm kin}^2\sim \braket{\tilde{t}_{ij}}^2$ is the renormalized electronic band stiffness, and $\kappa_{\rm drag}, \Sigma_{\rm drag} $ are the linearized contributions from $F_{\rm drag}(t)$.

\bibliography{refs}

@article{yang2025photoinduced,
  title={Photoinduced pattern formation and melting of charge density wave order},
  author={Yang, Lingyu and Chern, Gia-Wei},
  journal={Physical Review B},
  volume={111},
  number={9},
  pages={094208},
  year={2025},
  publisher={APS}
}

@article{Shi2018,
   author = {Tao Shi and Eugene Demler and J. Ignacio Cirac},
   journal = {Annals of Physics},
   title = {Variational study of fermionic and bosonic systems with non-Gaussian states: Theory and applications},
   volume = {390},
   year = {2018},
   doi = {10.1016/j.aop.2017.11.014}
}

@article{PhysRevB.101.035134,
  title = {Charge-density-wave melting in the one-dimensional Holstein model},
  author = {Stolpp, Jan and Herbrych, Jacek and Dorfner, Florian and Dagotto, Elbio and Heidrich-Meisner, Fabian},
  journal = {Phys. Rev. B},
  volume = {101},
  issue = {3},
  pages = {035134},
  numpages = {18},
  year = {2020},
  month = {Jan},
  publisher = {American Physical Society},
  doi = {10.1103/PhysRevB.101.035134},
  url = {https://link.aps.org/doi/10.1103/PhysRevB.101.035134}
}

@article{PhysRevB.97.155136,
  title = {Nonthermal switching of charge order: Dynamical slowing down and optimal control},
  author = {Sch\"uler, Michael and Murakami, Yuta and Werner, Philipp},
  journal = {Phys. Rev. B},
  volume = {97},
  issue = {15},
  pages = {155136},
  numpages = {11},
  year = {2018},
  month = {Apr},
  publisher = {American Physical Society},
  doi = {10.1103/PhysRevB.97.155136},
  url = {https://link.aps.org/doi/10.1103/PhysRevB.97.155136}
}

@article{PhysRevResearch.2.043258,
  title = {Zero-temperature phases of the two-dimensional Hubbard-Holstein model: A non-Gaussian exact diagonalization study},
  author = {Wang, Yao and Esterlis, Ilya and Shi, Tao and Cirac, J. Ignacio and Demler, Eugene},
  journal = {Phys. Rev. Res.},
  volume = {2},
  issue = {4},
  pages = {043258},
  numpages = {19},
  year = {2020},
  month = {Nov},
  publisher = {American Physical Society},
  doi = {10.1103/PhysRevResearch.2.043258},
  url = {https://link.aps.org/doi/10.1103/PhysRevResearch.2.043258}
}

@article{ Singer_at_al,
  title = {Photoinduced Enhancement of the Charge Density Wave Amplitude},
  author = {Singer, A. and Patel, S. K. K. and Kukreja, R. and Uhl\'{\i}\ifmmode \check{r}\else \v{r}\fi{}, V. and Wingert, J. and Festersen, S. and Zhu, D. and Glownia, J. M. and Lemke, H. T. and Nelson, S. and Kozina, M. and Rossnagel, K. and Bauer, M. and Murphy, B. M. and Magnussen, O. M. and Fullerton, E. E. and Shpyrko, O. G.},
  journal = {Phys. Rev. Lett.},
  volume = {117},
  issue = {5},
  pages = {056401},
  numpages = {6},
  year = {2016},
  month = {Jul},
  publisher = {American Physical Society},
  doi = {10.1103/PhysRevLett.117.056401},
  url = {https://link.aps.org/doi/10.1103/PhysRevLett.117.056401}
}

@article{maklar2021nonequilibrium,
  title={Nonequilibrium charge-density-wave order beyond the thermal limit},
  author={Maklar, Julian and Windsor, Yoav William and Nicholson, Christopher W and Puppin, Michele and Walmsley, Philip and Esposito, Vincent and Porer, M and Rittmann, Jochen and Leuenberger, Dominik and Kubli, M and others},
  journal={Nature Communications},
  volume={12},
  number={1},
  pages={2499},
  year={2021},
  doi={ https://doi.org/10.1038/s41467-021-22778-w},
  publisher={Nature Publishing Group UK London}
}

@article{merlin1997generating_impulsive,
  title={Generating coherent THz phonons with light pulses},
  author={Merlin, R},
  journal={Solid state communications},
  volume={102},
  number={2-3},
  pages={207--220},
  year={1997},
  publisher={Elsevier},
    doi={10.1016/S0038-1098(96)00721-1}
}

@article{Chaves_Cerventes_arpes,
  title = {Charge Density Wave Melting in One-Dimensional Wires with Femtosecond Subgap Excitation},
  author = {Ch\'avez-Cervantes, M. and Topp, G. E. and Aeschlimann, S. and Krause, R. and Sato, S. A. and Sentef, M. A. and Gierz, I.},
  journal = {Phys. Rev. Lett.},
  volume = {123},
  issue = {3},
  pages = {036405},
  numpages = {6},
  year = {2019},
  month = {Jul},
  publisher = {American Physical Society},
  doi = {10.1103/PhysRevLett.123.036405},
  url = {https://link.aps.org/doi/10.1103/PhysRevLett.123.036405}
}

@article{PhysRevLett.130.146901,
  title = {Origin of Immediate Damping of Coherent Oscillations in Photoinduced Charge-Density-Wave Transition},
  author = {Liu, Wen-Hao and Gu, Yu-Xiang and Wang, Zhi and Li, Shu-Shen and Wang, Lin-Wang and Luo, Jun-Wei},
  journal = {Phys. Rev. Lett.},
  volume = {130},
  issue = {14},
  pages = {146901},
  numpages = {7},
  year = {2023},
  month = {Apr},
  publisher = {American Physical Society},
  doi = {10.1103/PhysRevLett.130.146901},
  url = {https://link.aps.org/doi/10.1103/PhysRevLett.130.146901}
}

@article{eichberger2010snapshots,
  title={Snapshots of cooperative atomic motions in the optical suppression of charge density waves},
  author={Eichberger, Maximilian and Sch{\"a}fer, Hanjo and Krumova, Marina and Beyer, Markus and Demsar, Jure and Berger, Helmuth and Moriena, Gustavo and Sciaini, Germ{\'a}n and Miller, RJ Dwayne},
  journal={Nature},
  volume={468},
  number={7325},
  pages={799--802},
  year={2010},
  publisher={Nature Publishing Group UK London}, 
  doi ={10.1038/nature09539}
}

@article{Shen_arpes_CDW_melting_and_AM_TbTE3,
  title={Transient electronic structure and melting of a charge density wave in TbTe3},
  author={Schmitt, Felix and Kirchmann, Patrick S and Bovensiepen, Uwe and Moore, Rob G and Rettig, Laurenz and Krenz, Marcel and Chu, J-H and Ru, Nancy and Perfetti, Luca and Lu, DH and others},
  journal={Science},
  volume={321},
  number={5896},
  pages={1649--1652},
  year={2008},
  publisher={American Association for the Advancement of Science}, 
  doi ={10.1126/science.1160778}
}

@article{Dresselhaus_coherant_phonon,
  title = {Theory for displacive excitation of coherent phonons},
  author = {Zeiger, H. J. and Vidal, J. and Cheng, T. K. and Ippen, E. P. and Dresselhaus, G. and Dresselhaus, M. S.},
  journal = {Phys. Rev. B},
  volume = {45},
  issue = {2},
  pages = {768--778},
  numpages = {0},
  year = {1992},
  month = {Jan},
  publisher = {American Physical Society},
  doi = {10.1103/PhysRevB.45.768},
  url = {https://link.aps.org/doi/10.1103/PhysRevB.45.768}
}

@article{coherent_phonons_DECP,
  title = {Coherent Phonons and Quasiparticle Renormalization in Semimetals from First Principles},
  author = {Emeis, Christoph and Jauernik, Stephan and Dahiya, Sunil and Pan, Yiming and Jensen, Carl E. and Hein, Petra and Bauer, Michael and Caruso, Fabio},
  journal = {Phys. Rev. X},
  volume = {15},
  issue = {2},
  pages = {021039},
  numpages = {17},
  year = {2025},
  month = {May},
  publisher = {American Physical Society},
  doi = {10.1103/PhysRevX.15.021039},
  url = {https://link.aps.org/doi/10.1103/PhysRevX.15.021039}
}

@article{cdw_melting_demser,
  title = {Nonthermal Melting of a Charge Density Wave in ${\mathrm{TiSe}}_{2}$},
  author = {M\"ohr-Vorobeva, E. and Johnson, S. L. and Beaud, P. and Staub, U. and De Souza, R. and Milne, C. and Ingold, G. and Demsar, J. and Schaefer, H. and Titov, A.},
  journal = {Phys. Rev. Lett.},
  volume = {107},
  issue = {3},
  pages = {036403},
  numpages = {4},
  year = {2011},
  month = {Jul},
  publisher = {American Physical Society},
  doi = {10.1103/PhysRevLett.107.036403},
  url = {https://link.aps.org/doi/10.1103/PhysRevLett.107.036403}
}

@article{rettig_arpes_DyTE3_persistent_cdw,
  title={Persistent order due to transiently enhanced nesting in an electronically excited charge density wave},
  author={Rettig, L and Cort{\'e}s, R and Chu, J-H and Fisher, IR and Schmitt, F and Moore, RG and Shen, Z-X and Kirchmann, PS and Wolf, Martin and Bovensiepen, Uwe},
  journal={Nature communications},
  volume={7},
  number={1},
  pages={10459},
  year={2016},
  publisher={Nature Publishing Group UK London}, 
  doi={10.1038/ncomms10459}
}

@article{Cavalleri_cdw_melting,
  title = {Clocking the Melting Transition of Charge and Lattice Order in $1T\mathrm{\text{\ensuremath{-}}}{\mathrm{TaS}}_{2}$ with Ultrafast Extreme-Ultraviolet Angle-Resolved Photoemission Spectroscopy},
  author = {Petersen, J. C. and Kaiser, S. and Dean, N. and Simoncig, A. and Liu, H. Y. and Cavalieri, A. L. and Cacho, C. and Turcu, I. C. E. and Springate, E. and Frassetto, F. and Poletto, L. and Dhesi, S. S. and Berger, H. and Cavalleri, A.},
  journal = {Phys. Rev. Lett.},
  volume = {107},
  issue = {17},
  pages = {177402},
  numpages = {5},
  year = {2011},
  month = {Oct},
  publisher = {American Physical Society},
  doi = {10.1103/PhysRevLett.107.177402},
  url = {https://link.aps.org/doi/10.1103/PhysRevLett.107.177402}
}

@article{switching_hidden_state,
   title={Ultrafast Switching to a Stable Hidden Quantum State in an Electronic Crystal},
   volume={344},
   ISSN={1095-9203},
   url={http://dx.doi.org/10.1126/science.1241591},
   DOI={10.1126/science.1241591},
   number={6180},
   journal={Science},
   publisher={American Association for the Advancement of Science (AAAS)},
   author={Stojchevska, L. and Vaskivskyi, I. and Mertelj, T. and Kusar, P. and Svetin, D. and Brazovskii, S. and Mihailovic, D.},
   year={2014},
   month=Apr, pages={177–180} }

@article{zhou2021nonequilibrium,
  title={Nonequilibrium dynamics of spontaneous symmetry breaking into a hidden state of charge-density wave},
  author={Zhou, Faran and Williams, Joseph and Sun, Shuaishuai and Malliakas, Christos D and Kanatzidis, Mercouri G and Kemper, Alexander F and Ruan, Chong-Yu},
  journal={Nature communications},
  volume={12},
  number={1},
  pages={566},
  year={2021},
  doi={10.1038/s41467-020-20834-5},
  publisher={Nature Publishing Group UK London}, 
  url={https://www.nature.com/articles/s41467-020-20834-5}
}

@article{Kogar_2020,
   title={Light-induced charge density wave in LaTe3},
   volume={16},
   ISSN={1745-2481},
   url={http://dx.doi.org/10.1038/s41567-019-0705-3},
   DOI={10.1038/s41567-019-0705-3},
   number={2},
   journal={Nature Physics},
   publisher={Springer Science and Business Media LLC},
   author={Kogar, Anshul and Zong, Alfred and Dolgirev, Pavel E. and Shen, Xiaozhe and Straquadine, Joshua and Bie, Ya-Qing and Wang, Xirui and Rohwer, Timm and Tung, I-Cheng and Yang, Yafang and Li, Renkai and Yang, Jie and Weathersby, Stephen and Park, Suji and Kozina, Michael E. and Sie, Edbert J. and Wen, Haidan and Jarillo-Herrero, Pablo and Fisher, Ian R. and Wang, Xijie and Gedik, Nuh},
   year={2020},
   month=Nov, pages={159–163} }

@article{topological_defects_nature_physics,
  title={Evidence for topological defects in a photoinduced phase transition},
  author={Zong, Alfred and Kogar, Anshul and Bie, Ya-Qing and Rohwer, Timm and Lee, Changmin and Baldini, Edoardo and Erge{\c{c}}en, Emre and Yilmaz, Mehmet B and Freelon, Byron and Sie, Edbert J and others},
  journal={Nature Physics},
  volume={15},
  number={1},
  pages={27--31},
  year={2019},
  publisher={Nature Publishing Group UK London}, 
  doi={10.1038/s41567-018-0311-9}
}

@article{gruner1988dynamics,
  title={The dynamics of charge-density waves},
  author={Gr{\"u}ner, George},
  journal={Reviews of modern physics},
  volume={60},
  number={4},
  pages={1129},
  year={1988},
  publisher={APS}
}

@book{gruner2018density,
  title={Density waves in solids},
  author={Gruner, George},
  year={2018},
  publisher={CRC press}
}

@article{shi_jiang_2026,
  title={Scalable Simulation of Strongly Correlated Electron-Phonon Systems via Non-Gaussian Matrix Product States},
  author={Jiang, Siyuan and Shi, Tao},
  journal={arXiv preprint arXiv:2607.08176},
  doi = {10.48550/arXiv.2607.08176},
  year={2026}
}

@article{Jansen2020,
  title = {Finite-temperature density-matrix renormalization group method for electron-phonon systems: Thermodynamics and {H}olstein-polaron spectral functions},
  author = {Jansen, David and Bon\v{c}a, Janez and Heidrich-Meisner, Fabian},
  journal = {Phys. Rev. B},
  volume = {102},
  pages = {165155},
  year = {2020},
  doi = {10.1103/PhysRevB.102.165155}
}

@article{TenBrink2022,
  title = {Real-time non-adiabatic dynamics in the one-dimensional {H}olstein model: Trajectory-based vs exact methods},
  author = {ten Brink, Michael and Gr{\"a}ber, Stefan and Hopjan, Miroslav and Jansen, David and Stolpp, Jan and Heidrich-Meisner, Fabian and Bl{\"o}chl, Peter E.},
  journal = {J. Chem. Phys.},
  volume = {156},
  pages = {234109},
  year = {2022},
  doi = {10.1063/5.0092063}
}

@article{delaTorre2021,
  title = {Colloquium: Nonthermal pathways to ultrafast control in quantum materials},
  author = {de la Torre, Alberto and Kennes, Dante M. and Claassen, Martin and Gerber, Simon and McIver, James W. and Sentef, Michael A.},
  journal = {Rev. Mod. Phys.},
  volume = {93},
  pages = {041002},
  year = {2021},
  doi = {10.1103/RevModPhys.93.041002}
}

@article{Cotlet2019,
  title = {Transport of Neutral Optical Excitations Using Electric Fields},
  author = {Cotle{\ifmmode \mbox{\c{t}}\else \c{t}\fi{}}, Ovidiu and Pientka, Falko and Schmidt, Richard and Zarand, Gergely and Demler, Eugene and Imamoglu, Atac},
  journal = {Phys. Rev. X},
  volume = {9},
  issue = {4},
  pages = {041019},
  numpages = {33},
  year = {2019},
  month = {Oct},
  publisher = {American Physical Society},
  doi = {10.1103/PhysRevX.9.041019},
  url = {https://link.aps.org/doi/10.1103/PhysRevX.9.041019}
}

@article{Bond2024,
  title = {Open quantum dynamics with variational non-{G}aussian states and the truncated {W}igner approximation},
  author = {Bond, Liam J. and Gerritsen, Bas and Min{\'a}{\v{r}}, Ji{\v{r}}{\'i} and Young, Jeremy T. and Schachenmayer, Johannes and Safavi-Naini, Arghavan},
  journal = {J. Chem. Phys.},
  volume = {161},
  pages = {184113},
  year = {2024},
  doi = {10.1063/5.0226268}
}

@article{Huber2014,
  title = {Coherent Structural Dynamics of a Prototypical Charge-Density-Wave-to-Metal Transition},
  author = {Huber, T. and Mariager, S. O. and Ferrer, A. and Sch{\"a}fer, H. and Johnson, J. A. and Gr{\"u}bel, S. and L{\"u}bcke, A. and Huber, L. and Kubacka, T. and Dornes, C. and Laulhe, C. and Ravy, S. and Ingold, G. and Beaud, P. and Demsar, J. and Johnson, S. L.},
  journal = {Phys. Rev. Lett.},
  volume = {113},
  pages = {026401},
  year = {2014},
  doi = {10.1103/PhysRevLett.113.026401}
}

@article{Sentef2017,
  title = {Theory of Laser-Controlled Competing Superconducting and Charge Orders},
  author = {Sentef, Michael A. and Tokuno, Akiyuki and Georges, Antoine and Kollath, Corinna},
  journal = {Phys. Rev. Lett.},
  volume = {118},
  pages = {087002},
  year = {2017},
  doi = {10.1103/PhysRevLett.118.087002}
}

@article{Wandel2022,
  title = {Enhanced charge density wave coherence in a light-quenched, high-temperature superconductor},
  author = {Wandel, S. and Boschini, F. and da Silva Neto, E. H. and Shen, L. and Na, M. X. and Zohar, S. and Wang, Y. and Welch, S. B. and Seaberg, M. H. and Koralek, J. D. and Dakovski, G. L. and Hettel, W. and Lin, M.-F. and Moeller, S. P. and Schlotter, W. F. and Reid, A. H. and Minitti, M. P. and Boyle, T. and He, F. and Sutarto, R. and Liang, R. and Bonn, D. and Hardy, W. and Kaindl, R. A. and Hawthorn, D. G. and Lee, J.-S. and Kemper, A. F. and Damascelli, A. and Giannetti, C. and Turner, J. J. and Coslovich, G.},
  journal = {Science},
  volume = {376},
  pages = {860--864},
  year = {2022},
  doi = {10.1126/science.abd7213}
}

@article{Mitrano2016,
  title = {Possible light-induced superconductivity in {$\mathrm{K}_3\mathrm{C}_{60}$} at high temperature},
  author = {Mitrano, M. and Cantaluppi, A. and Nicoletti, D. and Kaiser, S. and Perucchi, A. and Lupi, S. and Di Pietro, P. and Pontiroli, D. and Ricc{\`o}, M. and Clark, S. R. and Jaksch, D. and Cavalleri, A.},
  journal = {Nature},
  volume = {530},
  number = {7591},
  pages = {461--464},
  year = {2016},
  doi = {10.1038/nature16522}
}

@article{Nova2019,
  title = {Metastable ferroelectricity in optically strained {$\mathrm{SrTiO}_3$}},
  author = {Nova, T. F. and Disa, A. S. and Fechner, M. and Cavalleri, A.},
  journal = {Science},
  volume = {364},
  number = {6445},
  pages = {1075--1079},
  year = {2019},
  doi = {10.1126/science.aaw4911}
}

@article{Schaefer,
  title = {Collective modes in quasi-one-dimensional charge-density wave systems probed by femtosecond time-resolved optical studies},
  author = {Schaefer, H. and Kabanov, V. V. and Demsar, J.},
  journal = {Phys. Rev. B},
  volume = {89},
  issue = {4},
  pages = {045106},
  numpages = {13},
  year = {2014},
  month = {Jan},
  publisher = {American Physical Society},
  doi = {10.1103/PhysRevB.89.045106},
  url = {https://link.aps.org/doi/10.1103/PhysRevB.89.045106}
}

@article{Lee1974,
  title = {Conductivity from charge or spin density waves},
  author = {Lee, P. A. and Rice, T. M. and Anderson, P. W.},
  journal = {Solid State Communications},
  volume = {14},
  number = {8},
  pages = {703--709},
  year = {1974},
  doi = {10.1016/0038-1098(74)90868-0}
}

\end{document}